\documentclass[%
 aip,cha,
 amsmath,amssymb,
 preprint,floatfix,%
]{revtex4-1}

\usepackage[T1]{fontenc}
\usepackage{lmodern}
\usepackage{graphicx}
\usepackage{hyperref}
\usepackage[nopatch=footnote]{microtype}
\usepackage[caption=false]{subfig}
\usepackage{xurl}
\usepackage{setspace}

\begin{document}
\setlength{\textfloatsep}{8pt plus 2pt minus 4pt}
\setlength{\dbltextfloatsep}{10pt plus 2pt minus 4pt}

\title{FANTASTIC, an indirect-geometry TOF spectrometer designed for the ICONE neutron source}

\author{Kyriakos Karyos}
\email{kyriakos.karyos@cea.fr}

\author{Fr\'ed\'eric Ott}
\author{Xavier Fabr\`eges}

\affiliation{Laboratoire L\'eon Brillouin, CEA, CNRS, Universit\'e Paris-Saclay, CEA-Saclay, 91191 Gif-sur-Yvette, France}

\date{\today}

\begin{abstract}

We present the conceptual design and performance optimization of FANTASTIC, a versatile indirect-geometry time-of-flight (TOF) spectrometer developed for the ICONE High-Current Accelerator-driven Neutron Source (HiCANS) project. The goal is to propose an instrument as versatile as possible while remaining simple to implement, so that the construction cost is affordable at a HiCANS facility. We developed a digital twin in McStas to simulate neutron transport, energy analysis, and detection in detail and to evaluate the overall performance of the instrument.

The primary spectrometer features an optimized 35~m elliptical guide system, achieving a maximum brilliance transfer of up to 80\% and a sample flux of $2.0 \times 10^7~\mathrm{n\,s^{-1}\,cm^{-2}}$ over the $1.65$--$6~\text{\AA}$ wavelength band. The energy resolution can be adjusted in the $0.2$--$1~\mathrm{meV}$ range using a flexible pulse-shaping chopper cascade. The secondary spectrometer uses a vertically curved highly oriented pyrolytic graphite (HOPG) analyzer array spanning $120^\circ$ in the horizontal plane and allows momentum transfer measurements at energy transfers up to $25~\mathrm{meV}$.

Virtual experiments with isotropic scattering and single-crystal virtual models were used to test the event-mode data-reduction workflow. For these simulated cases, the reconstructed $S(Q,\hbar\omega)$ maps reproduce the expected excitation features and phonon dispersions. The FANTASTIC design offers broad phase-space coverage, flexible resolution settings, and compatibility with a wide range of sample environments, making the instrument well suited for inelastic neutron-scattering studies at HiCANS.

\end{abstract}


\maketitle


\section{Introduction} \label{introduction}

Neutron scattering is a powerful, non-destructive technique for investigating the structure and dynamics of matter across a wide range of length and timescales~\cite{Squires2012NeutronScattering}. Neutrons are highly sensitive to light elements, isotopic composition, and magnetic structures, and their wavelengths and energies are well matched to atomic distances and collective excitation energies in condensed matter. These characteristics make neutron scattering an essential tool in condensed matter physics, materials science, chemistry, biology, and energy research.

In recent decades, neutron scattering facilities have relied primarily on nuclear reactors and large spallation sources. To address the demand for smaller-scale, more accessible neutron facilities and beamtime, a new concept of accelerator-driven neutron sources, known as High-Current Accelerator-driven Neutron Sources (HiCANS), has emerged~\cite{Zakalek2025HiCANS}. These facilities use high-current, low-energy (tens of MeV) proton accelerators coupled to compact target--moderator assemblies to produce cold and thermal neutron beams with high brilliance.

Within this context, the ICONE project~\cite{icone1,icone2,Wagner2026ICONE} (\textit{Installation COmpacte de NEutrons}) has been proposed as the new French neutron scattering facility. Developed jointly by the CEA and the CNRS, ICONE aims to provide the French scientific community with a national neutron source based on HiCANS technology and capable of supporting a broad suite of neutron scattering instruments for both academic and industrial research. The facility is designed to deliver neutrons for instruments suitable for diffraction, spectroscopy, imaging, reflectometry and small-angle scattering.

\begin{figure}[!htbp]
    \centering
    \includegraphics[width=0.5\linewidth]{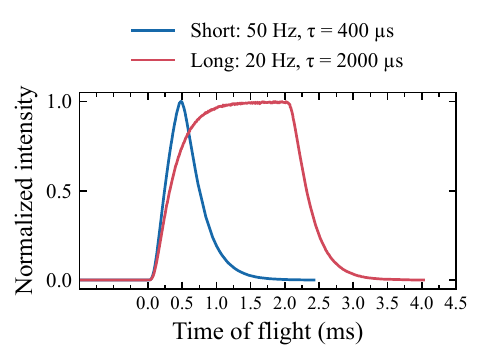}
    \caption{ICONE moderator time structures for the HF (red) and HR (blue) stations.}
    \label{fig:pulse_time_structure}
\end{figure}

ICONE includes two neutron production stations with different time structures, each optimized for specific instrument classes. The long-pulse, high-flux (HF) station is intended for instruments requiring high flux and moderate resolution, such as reflectometers and small-angle neutron-scattering instruments. The short-pulse, high-resolution (HR) station is designed for higher-resolution instruments, such as diffractometers and inelastic neutron-scattering spectrometers. The HF target will operate at 20~Hz with a 2~ms pulse (4\% duty cycle), while the HR target will operate at 50~Hz with a $400~\mu\mathrm{s}$ pulse (2\% duty cycle), giving a total accelerator duty cycle of 6\%. The moderator time structures are shown in Fig.~\ref{fig:pulse_time_structure}.

\begin{figure}[!htbp]
    \centering
    \includegraphics[width=0.5\linewidth]{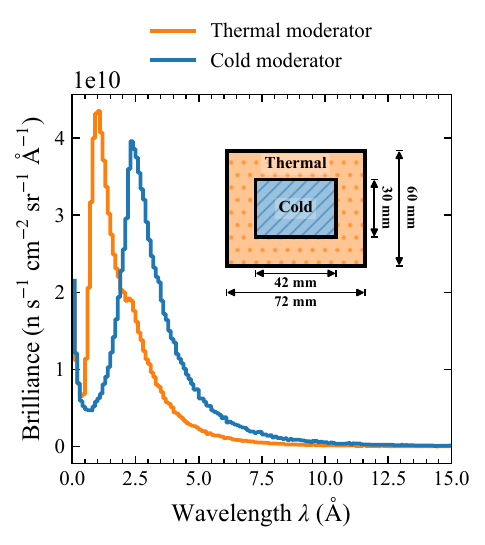}
    \caption{Thermal (orange) and cold (blue) mean neutron flux spectra over the corresponding emission areas of the ICONE moderator.}
    \label{fig:mod_spectra}
\end{figure}

Both stations share the same target--moderator--reflector (TMR) design and view two moderator regions, shown in Fig.~\ref{fig:mod_spectra}:
\begin{itemize}
    \item Cold moderator: $42 \times 30\,\mathrm{mm}^2$ (width $\times$ height).
    \item Thermal moderator: $15\,\mathrm{mm}$ rectangular ring around the cold moderator.
\end{itemize}

The Scientific Advisory Committee of the ICONE project has recommended the inclusion of a neutron spectroscopy instrument in the first phase of the facility, reflecting the strong demand for neutron spectroscopy within the French scientific community. Neutron spectroscopy encompasses a wide range of techniques, including direct-geometry time-of-flight (TOF) spectroscopy~\cite{Bewley2011LET}, indirect-geometry TOF spectroscopy~\cite{ToftPetersen2025BIFROST}, backscattering spectroscopy~\cite{Appel2018IN16B}, and neutron spin-echo spectroscopy~\cite{Schleger1997IN15}. Among these techniques, an indirect-geometry TOF spectrometer was selected as it offers a broad range of scientific applications while maintaining moderate construction costs and competitive performances.

The design of FANTASTIC builds on concepts developed for recent multiplexing neutron spectrometers, notably the Continuous Angle Multi-Energy Analysis (CAMEA) spectrometer at the Swiss Spallation Neutron Source (SINQ) at the Paul Scherrer Institute~\cite{Lass2023CAMEA} and BIFROST at the European Spallation Source (ESS) in Sweden~\cite{ToftPetersen2025BIFROST}. The design philosophy of FANTASTIC is to minimize instrumental complexity, thereby reducing construction costs and facilitating operation, while aiming to achieve performance competitive with existing spectrometers at established neutron scattering facilities such as SINQ.

\begin{figure}[!htbp]
    \centering
    \includegraphics[width=0.5\linewidth]{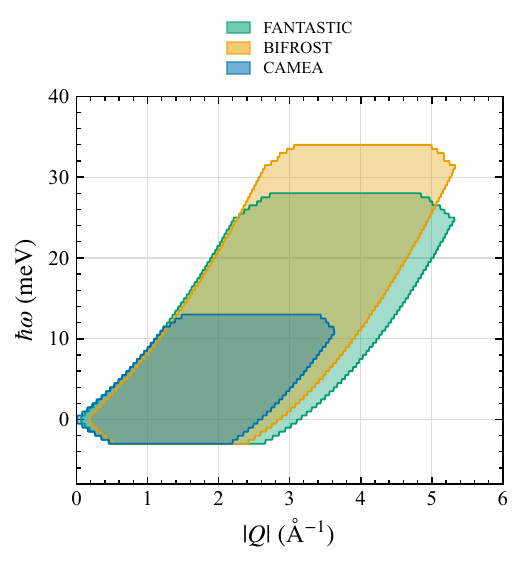}
    \caption{Comparison of the accessible momentum ($Q$) and energy ($\hbar\omega$) transfer ranges of FANTASTIC (green), BIFROST (orange), and CAMEA (blue).}
    \label{fig:kinematic_coverage_comparison}
\end{figure}

As illustrated in Fig.~\ref{fig:kinematic_coverage_comparison}, despite its relatively simple design, FANTASTIC offers broad kinematic coverage, substantially exceeding that of CAMEA and overlapping with a significant portion of that of BIFROST, highlighting its versatility for investigating a wide range of excitations.

\newpage
To maximize facility efficiency and performance, detailed numerical simulations and digital twins of the instruments have been developed. These digital twins enable instrument optimization, performance prediction, virtual experiments, and data reduction workflow development before construction. Here, we present the digital twin of FANTASTIC, an indirect-geometry time-of-flight spectrometer designed for the ICONE neutron source. FANTASTIC will be located at the ICONE high-resolution target station.

\section{Scientific case} \label{scientific_case}
The FANTASTIC spectrometer is a versatile, indirect-geometry time-of-flight (TOF) instrument designed to map collective excitations over an energy-transfer range of $0$--$25~\mathrm{meV}$ with an adjustable energy resolution in the $0.2$--$1~\mathrm{meV}$ range. Its primary spectrometer allows the beam to be tailored to user requirements and switched between high-resolution and high-flux configurations. This flexibility allows one instrument at a compact source to address a broad range of experimental needs. Scientific applications include the investigation of frustrated magnetism ~\cite{Grenier2007QuantumMagnetism}, altermagnetism~\cite{faure2025mnf2}, phonon dynamics, and the coupling between spin and lattice degrees of freedom in multifunctional materials.

A key requirement is the ability to probe widely differing energy scales. Low-energy magnetic excitations and quantum fluctuations often require an energy resolution better than $100~\mu\mathrm{eV}$ for energy transfers below about $5~\mathrm{meV}$, whereas hybrid spin-phonon modes and higher-energy lattice excitations can extend to energy transfers of $20$--$30~\mathrm{meV}$ or beyond. The instrument must therefore provide a flexible compromise among energy resolution, accessible energy range, and neutron flux.

\setstretch{0.95}

\section{Primary Spectrometer} \label{primary}

\begin{figure*}[!htbp]
    \centering
    \includegraphics[width=\textwidth]{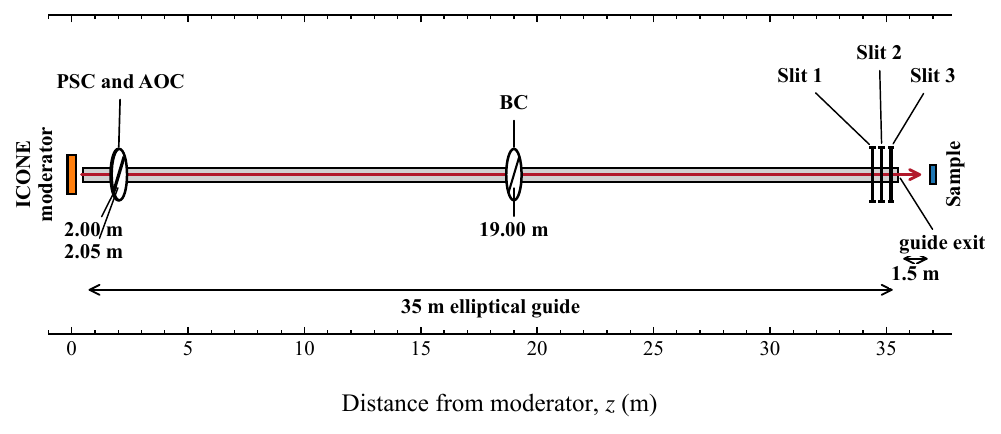}
    \caption{Schematic of the FANTASTIC primary spectrometer, including the guide, chopper cascade (PSC, pulse-shaping chopper; AOC, anti-frame-overlap chopper; BC, bandwidth chopper), and divergence slits.}
    \label{fig:primary_spectrometer}
\end{figure*}

The primary spectrometer, schematically shown in Fig.~\ref{fig:primary_spectrometer}, transports the neutrons from the ICONE moderator to the sample and shapes the incident beam. It consists of an elliptical guide, a set of disk choppers, and adjustable divergence slits. Together, these components control the neutron flux, wavelength band, pulse duration, and beam divergence. The instrument can therefore be adjusted for either higher flux or better energy resolution, depending on the requirements of the experiment.

\subsection{Guide System} \label{guide}

The guide system was optimized to provide a high neutron flux at the sample while preserving the required beam divergence. The optimization was performed for the following conditions:

  \begin{itemize}
      \item Wavelength range: $1.65$--$6~\text{\AA}$
      \item Sample size: $2 \times 2~\mathrm{cm}^2$
      \item Beam divergence: $\pm 1^\circ$
  \end{itemize}

The specified divergence, sample size, and moderator size require the guide to start close to the moderator to maximize the brilliance transfer while keeping its cross-section within a practical range. Elliptical guide geometries are commonly used to focus neutrons from a source region toward a sample while tailoring beam divergence~\cite{MartinRodriguez2016EllipticGuides}. The optimized geometry consists of a 35~m-long elliptical guide starting 50~cm from the moderator, with a maximum cross-section of $12 \times 12$~cm$^2$. The guide surfaces are coated with NiTi supermirrors with $m$-values ranging from 1.2 to 4. The highest $m$-values are used where the angular acceptance is largest, near the guide entrance and exit, over sections extending over a few meters. The supermirror substrate will be BOROFLOAT\textsuperscript{\textregistered} glass, which is suitable for moderate-flux sources and is expected to resist irradiation damage.

The relatively short flight path makes it difficult to implement a guide system that avoids a direct line of sight to the moderator. However, this is not expected to be a major limitation since the moderator is located above the fast neutron source, and there is therefore no direct line of sight to the source itself. In addition, the detectors are positioned below the scattering plane and receive neutrons reflected by the analyzer crystals.

The sample is positioned 1.5~m downstream of the guide exit. This spacing provides sufficient room for beam-shaping components and large sample environments. It also provides space for future instrument upgrades, including a 1~m-long focusing nose and neutron polarization equipment, such as a radio-frequency (RF) flipper and guide fields.

To perform this optimization, McStas~\cite{mcstas} via McStasScript~\cite{McStasScript} was coupled with the hyperparameter optimization library \textit{Optuna}~\cite{optuna,Akiba2019Optuna}. Rather than sampling the parameter space uniformly, \textit{Optuna} constructs probabilistic models of the objective function and iteratively focuses the sampling on the most promising regions of the search space. The optimization is driven by the focal parameters of the ellipse, namely the distances from the entrance of the guide to the first focal point $(l_{\mathrm{in},x},\, l_{\mathrm{in},y})$, and from the exit of the guide to the second focal point $(l_{\mathrm{out},x},\, l_{\mathrm{out},y})$.

\begin{figure*}[!htbp]
    \centering
    \begin{minipage}{0.95\textwidth}
        \centering
        \begin{minipage}[t]{0.48\linewidth}
            \centering
            \subfloat[Divergence distribution at the sample position.\label{fig:guide_divergence_2d}]{%
                \includegraphics[width=\linewidth]{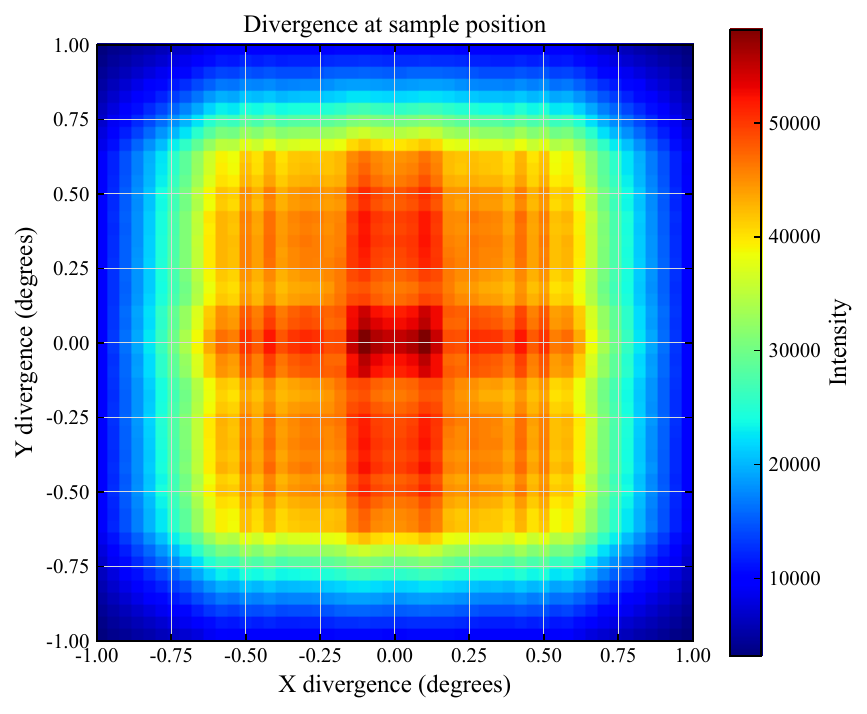}}

            \vspace{0.15cm}

            \subfloat[Horizontal and vertical divergence profiles.\label{fig:guide_divergence_profiles}]{%
                \includegraphics[width=\linewidth]{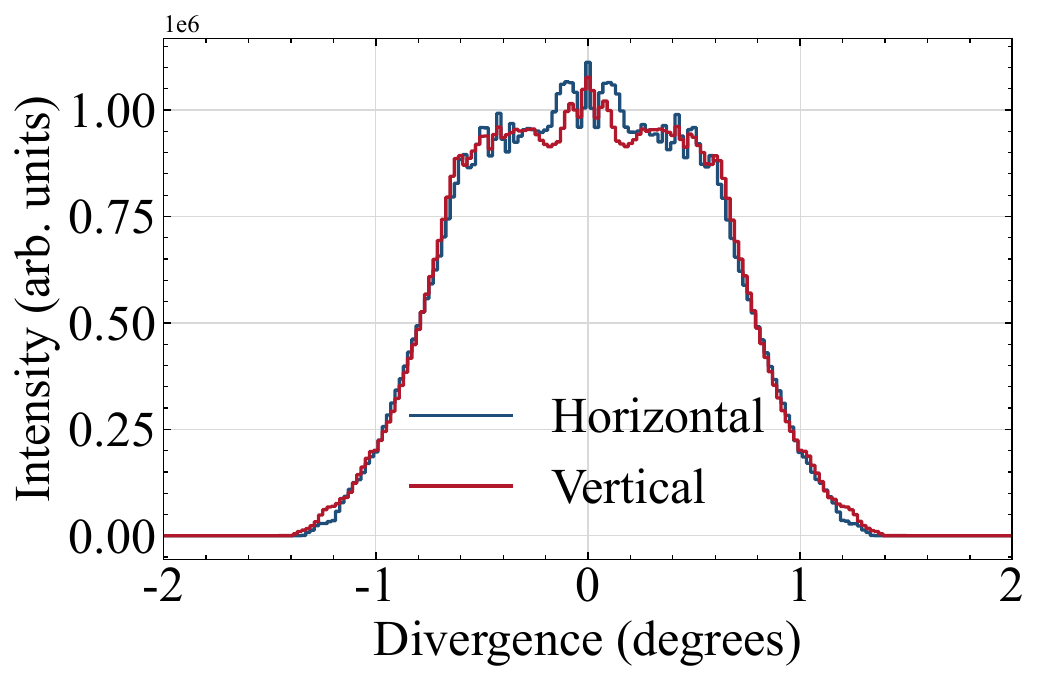}}
        \end{minipage}
        \hfill
        \begin{minipage}[t]{0.48\linewidth}
            \centering
            \subfloat[Beam footprint at the sample position.\label{fig:guide_flux_sample}]{%
                \includegraphics[width=\linewidth]{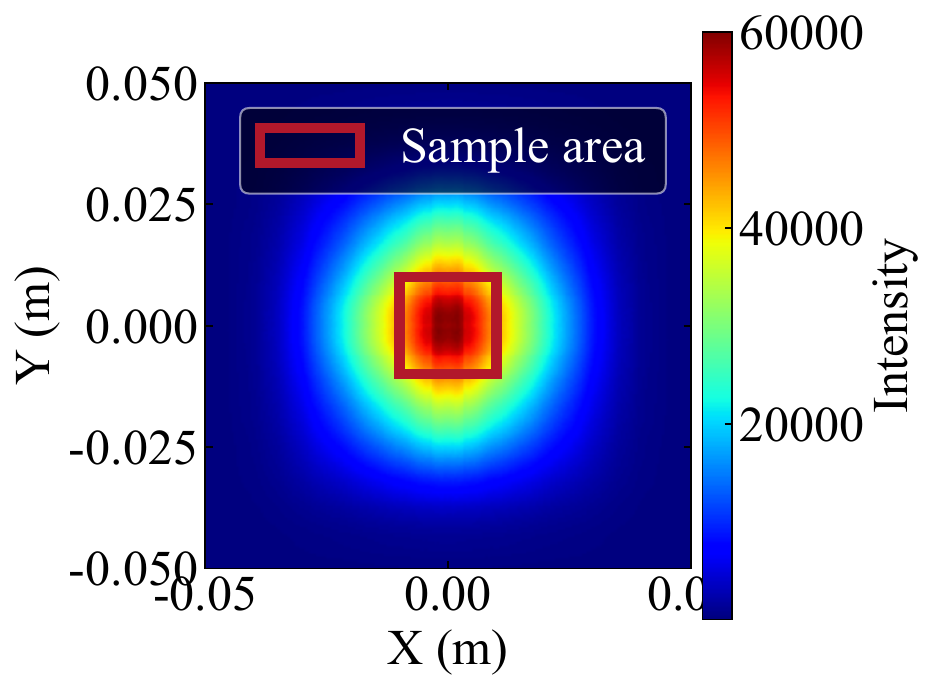}}

            \vspace{0.15cm}

            \subfloat[Horizontal flux profile through the beam center, $y=0$.\label{fig:guide_flux_cut}]{%
                \includegraphics[width=\linewidth]{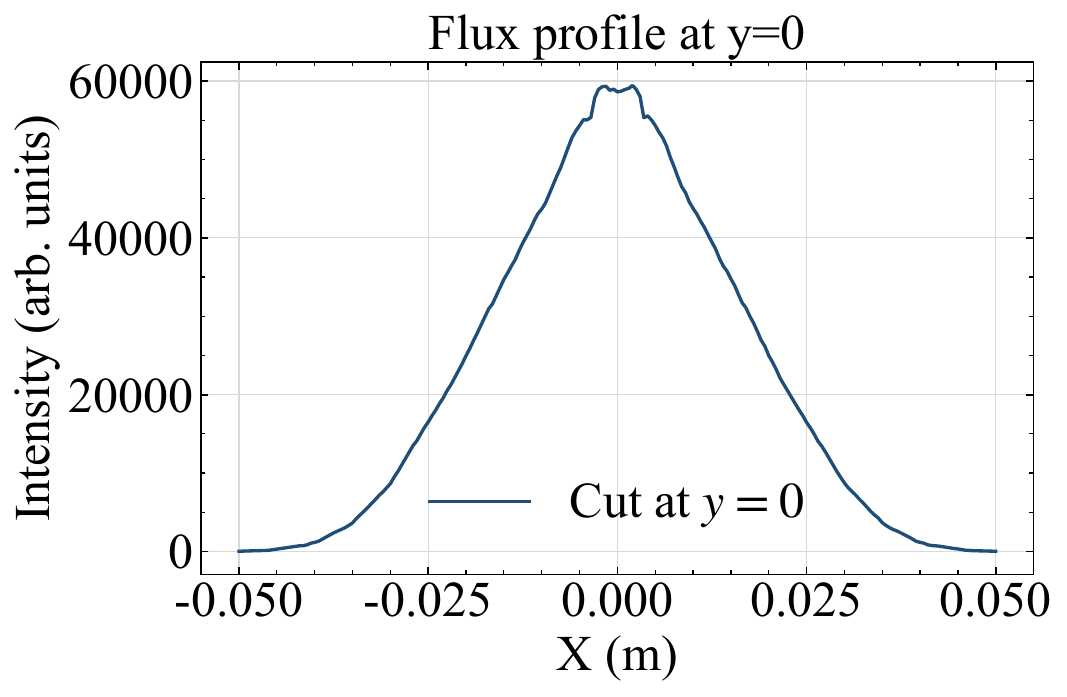}}
        \end{minipage}
    \end{minipage}
    \caption{Performance of the optimized FANTASTIC guide system, showing the spatial and angular distributions of the neutron beam at the sample position and their corresponding profiles.}
    \label{fig:guide_results}
\end{figure*}

Within this framework, \textit{McStasScript} defines an objective function that runs a simulation for each parameter set $(l_{\mathrm{in},x},\, l_{\mathrm{in},y},\, l_{\mathrm{out},x},\, l_{\mathrm{out},y})$. The function returns the total intensity, $I_{\text{total}}$, measured by a two-dimensional divergence monitor with the dimensions of the sample (\textit{Divergence\_monitor.comp}). The optimization maximizes $I_{\text{total}}$. The resulting optimal parameter values are:
\[
\begin{aligned}
(l_{\mathrm{in},x}, l_{\mathrm{in},y}) &= (0.611, 1.046)\,\mathrm{m},\\
(l_{\mathrm{out},x}, l_{\mathrm{out},y}) &= (1.683, 1.945)\,\mathrm{m}.
\end{aligned}
\]
The difference between the optimized horizontal and vertical focal lengths arises from the asymmetric moderator cross-section of $42 \times 30~\mathrm{mm}^2$ (width $\times$ height). Over the wavelength range $1.65<\lambda<6~\text{\AA}$, the neutron flux at the sample position reaches $\Phi=2.12\times10^7~\mathrm{n\,s^{-1}\,cm^{-2}}$, with a maximum brilliance transfer of approximately $80\%$. The mean brilliance transfer over the wavelength range $2<\lambda<4~\text{\AA}$ is approximately $70\%$. The angular and spatial beam distributions and their profiles are shown in Fig.~\ref{fig:guide_results}.

Elliptical guide systems can be sensitive to misalignment between sections. To assess the effect of positioning errors in the segmented guide, independent horizontal and vertical displacements were applied at the entrance and exit of each of the 14 intermediate sections. The displacements were sampled randomly within $\pm0.2$~mm.

\begin{figure}[!htbp]
    \centering
    \includegraphics[width=0.5\linewidth]{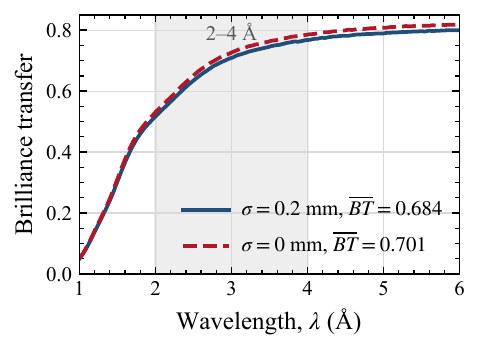}
    \caption{Brilliance transfer of the optimized guide as a function of wavelength for the perfectly aligned configuration and with random misalignments of up to $\pm0.2~\mathrm{mm}$. }
    \label{fig:guide_brilliance_transfer}
\end{figure}

Fig.~\ref{fig:guide_brilliance_transfer} compares the brilliance transfer of the ideal guide with that obtained after introducing these misalignments. In the range of $2<\lambda<4~\text{\AA}$, the mean brilliance transfer decreases from 0.701 for the perfectly aligned guide to 0.684 for the misaligned configuration, corresponding to a relative loss of approximately 2.4\%.

\subsection{Chopper System} \label{choppers}

The chopper system consists of three disk choppers: a pulse-shaping chopper (PSC), an anti-frame-overlap chopper (AOC), and a bandwidth chopper (BC). Their main characteristics are summarized in Table~\ref{tab:choppers}.

\begin{table}[!htbp]
    \centering
    \caption{Main characteristics of the FANTASTIC chopper system.}
    \label{tab:choppers}
    \small
    \renewcommand{\arraystretch}{1.15}

    \begin{tabular*}{\columnwidth}{@{\extracolsep{\fill}}lccc@{}}
        \hline
        Chopper &
        \shortstack{Opening\\($^\circ$)} &
        \shortstack{Frequency\\(Hz)} &
        \shortstack{Distance from\\moderator\\(m)} \\
        \hline
        PSC & 14 / 140 & 50--300 & 2.00 \\
        AOC & 40 & 50 & 2.05 \\
        BC  & 120 & 50 & 19.00 \\
        \hline
    \end{tabular*}
\end{table}

The main role of the pulse-shaping chopper (PSC) is to adjust the effective neutron pulse length. As the energy resolution improves with decreasing pulse duration, this chopper allows the resolution of the instrument to be adjusted according to the requirements of a given experiment, at the cost of neutron flux. For this reason, the PSC is placed as close as possible to the moderator.

\begin{figure}[!htbp]
    \centering
    \includegraphics[width=0.5\linewidth]{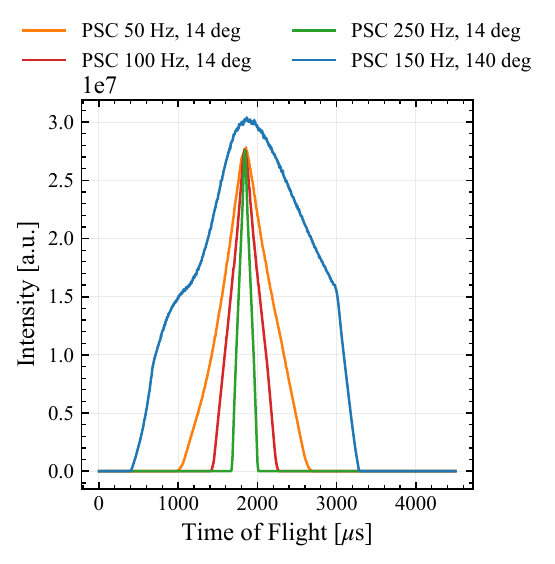}
    \caption{Time-of-flight distribution immediately downstream of the PSC for the high-flux and high-resolution configurations.}
    \label{fig:psc_tof_full}
\end{figure}

\begin{figure}[!htbp]
    \centering
    \includegraphics[width=0.5\linewidth]{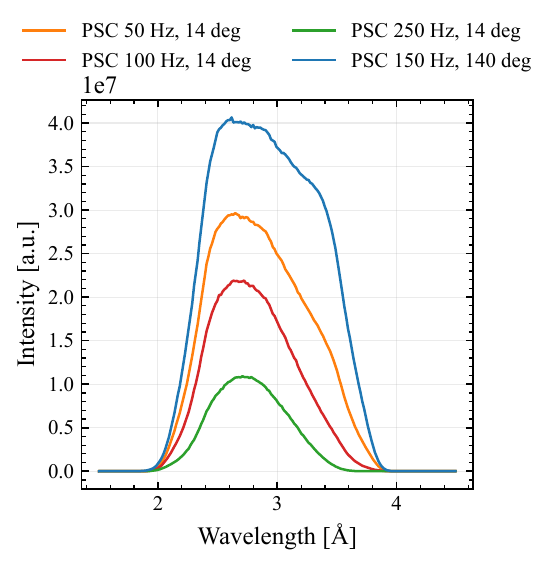}
    \caption{Wavelength distribution at the sample position for the different PSC configurations.}
    \label{fig:psc_lambda}
\end{figure}

FANTASTIC will employ two distinct PSC openings: one of $140^\circ$ (high-flux configuration) and another of $14^\circ$ (high-resolution configuration). The $140^\circ$ aperture is designed to asymmetrically tailor the neutron pulse as a function of wavelength, thereby reducing the wavelength dependence of the instrumental resolution and effectively flattening the resolution curve.  The $14^\circ$ aperture enables further shortening of the pulse, allowing for a significantly higher instrumental resolution at the cost of reduced neutron flux at the sample position. When the PSC is operated with a $14^\circ$ opening at 50~Hz, the neutron flux at the sample position is reduced by approximately 35\%. This reduction increases to about 60\% at 100~Hz and reaches 85\% at 250~Hz.
The wavelength resolution associated with the pulse-shaping chopper is given by
\begin{equation}
    \frac{\Delta\lambda}{\lambda}
    \approx \frac{h\,\Delta t_{\mathrm{PSC}}}{m_n L\lambda}
    = \frac{h}{m_n L\lambda}
      \frac{\theta_{\mathrm{PSC}}}{2\pi f_{\mathrm{PSC}}},
    \label{eq:wavelength_resolution_psc}
\end{equation}

where $h$ is Planck's constant, $m_n$ is the neutron mass, $L$ is the moderator-to-sample flight-path length, and $\lambda$ is the neutron wavelength. In Eq.~\eqref{eq:wavelength_resolution_psc}, the pulse duration $\Delta t_{\mathrm{PSC}}$ is determined by the effective angular opening $\theta_{\mathrm{PSC}}$ (in radians) and the rotation frequency $f_{\mathrm{PSC}}$ of the pulse-shaping chopper. Reducing $\Delta t_{\mathrm{PSC}}$, either by decreasing the angular opening or increasing the rotation frequency, improves the wavelength resolution by reducing $\Delta\lambda/\lambda$, generally at the expense of neutron flux at the sample position.
The effect of the pulse-shaping chopper (PSC) is illustrated in Figs.~\ref{fig:psc_tof_full} and~\ref{fig:psc_lambda}. Fig.~\ref{fig:psc_tof_full} shows the time-of-flight distribution immediately downstream of the PSC. The high-flux configuration produces a broad distribution, whereas the $14^\circ$ opening narrows the transmitted pulse, with the pulse width decreasing further as the PSC rotation frequency increases.

The corresponding wavelength distributions at the sample position are shown in Fig.~\ref{fig:psc_lambda}. The narrower temporal acceptance of the high-resolution configurations reduces both the transmitted wavelength range and neutron intensity, illustrating the trade-off between flux and wavelength resolution.

\begin{figure}[!htbp]
    \centering
    \includegraphics[width=0.5\linewidth]{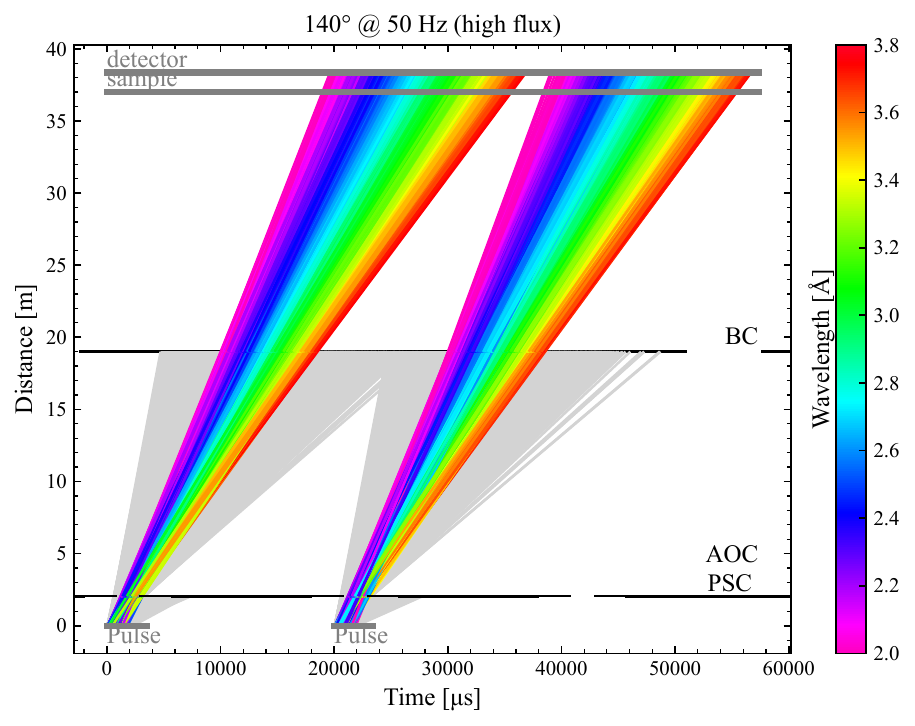}
    \caption{Time-distance diagram showing neutron propagation through the PSC, AOC, and BC to the sample and detector for the high-flux configuration ($140^\circ$ opening at 50~Hz). The diagram was generated using \textit{Tof}~\cite{scipp_tof}.}
    \label{fig:tof_distance_plot}
\end{figure}

At high rotational frequencies, the PSC can generate secondary sub-pulses. These are suppressed by the anti-frame-overlap chopper (AOC), located immediately downstream of the PSC at 2.05~m. The bandwidth chopper (BC), positioned at 19~m from the moderator, defines the usable wavelength band transmitted to the sample. The propagation of the neutron pulses through the complete chopper system is shown in Fig.~\ref{fig:tof_distance_plot}.

\clearpage

\subsection{Beam shaping}\label{jaws}

\begin{figure}[!htbp]
    \centering
    \includegraphics[width=0.4\linewidth]{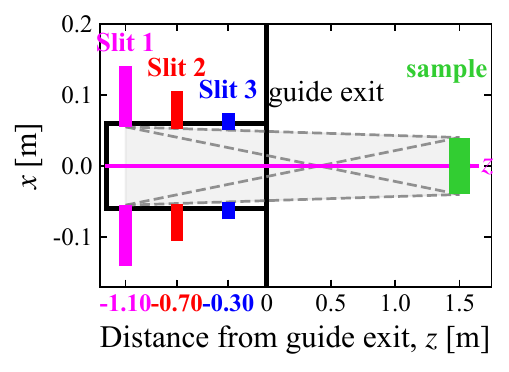}
\caption{Schematic of the slit configuration used to control the beam divergence.}
\label{fig:jaws}
\end{figure}

The instrument will be equipped with divergence slits located within the guide, as illustrated in Fig.~\ref{fig:jaws}. These slits enable an independent reduction of the beam divergence in the vertical and horizontal directions. A decrease in horizontal divergence leads to an improvement in the instrument’s \(Q\)-resolution, while a decrease in the vertical divergence of the beam results in a modest improvement in the energy resolution.

The slits' widths and heights are set by the target horizontal and vertical beam divergences, $\Delta\theta_x$ and $\Delta\theta_y$, at the sample. For a slit located at a distance $L_s$ from the sample, the horizontal and vertical openings are
\[
\begin{aligned}
w_s &= w_{\mathrm{sample}} + 2L_s \tan\left(\Delta\theta_x\right), \\
h_s &= h_{\mathrm{sample}}+2L_s \tan\left(\Delta\theta_y\right),
\end{aligned}
\]
where $\Delta\theta_x$ and $\Delta\theta_y$ are the horizontal and vertical half widths at half maximum (HWHM) of the divergence distributions and $w_{\mathrm{sample}}$ and $h_{\mathrm{sample}}$ are the horizontal and vertical sample dimensions.

It is also important to note that the minimum achievable divergence is limited by the sample dimensions with $\Delta\theta_x^{\text{min}} = \tan^{-1}\!\left(\frac{w_{\mathrm{sample}}}{2L_s}\right)$ and $\Delta\theta_y^{\text{min}} = \tan^{-1}\!\left(\frac{h_{\mathrm{sample}}}{2L_s}\right)$.

Thus, to fully illuminate the sample, reducing the divergence requires either a smaller sample or a greater distance between the slit and the sample.

\begin{figure}[!htbp]
    \centering
    \includegraphics[width=0.4\linewidth]{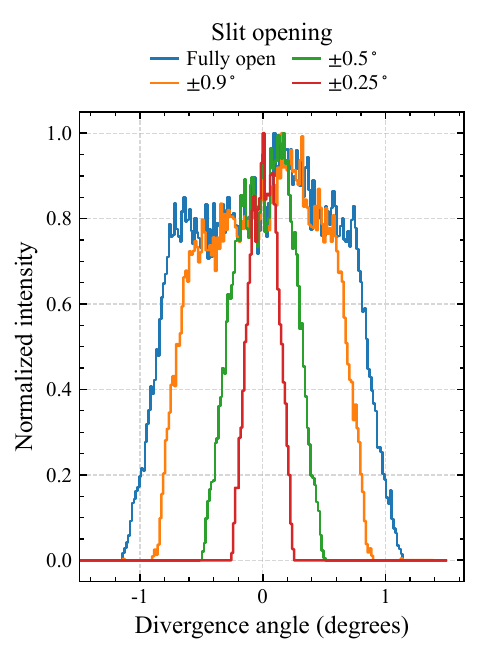}
\caption{Horizontal divergence distributions at the sample position for different horizontal slit openings, with the vertical slits kept fully open.}
    \label{fig:jaws_flux}
\end{figure}

As expected, reducing the slit openings decreases the beam divergence at the sample position but also reduces the neutron flux reaching the sample. Fig.~\ref{fig:jaws_flux} shows the horizontal divergence distribution at the sample position for different horizontal slit settings.

\section{Secondary Spectrometer}

The FANTASTIC secondary spectrometer analyzes the energy and momentum of neutrons scattered by the sample. It comprises the sample station, a two-stage collimation system, harmonic filters, an array of vertically focusing highly oriented pyrolytic graphite (HOPG) analyzers, and position-sensitive ${}^3$He detector tubes. Its geometry provides broad angular acceptance while maintaining energy discrimination and limiting background and cross-talk between neighboring channels~\cite{ToftPetersen2025BIFROST}.

\begin{figure*}[!htbp]
    \centering

    \begin{minipage}[t]{0.49\textwidth}
        \centering
        \includegraphics[width=\linewidth]{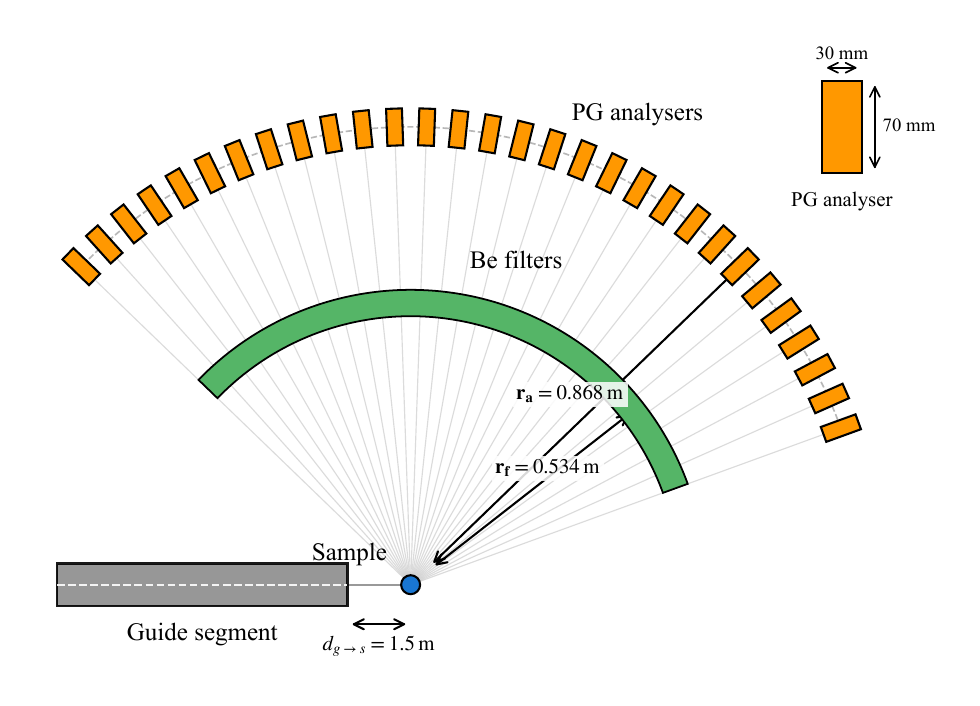}
        \par
        \small (a)
    \end{minipage}
    \hfill
    \begin{minipage}[t]{0.49\textwidth}
        \centering
        \includegraphics[width=\linewidth]{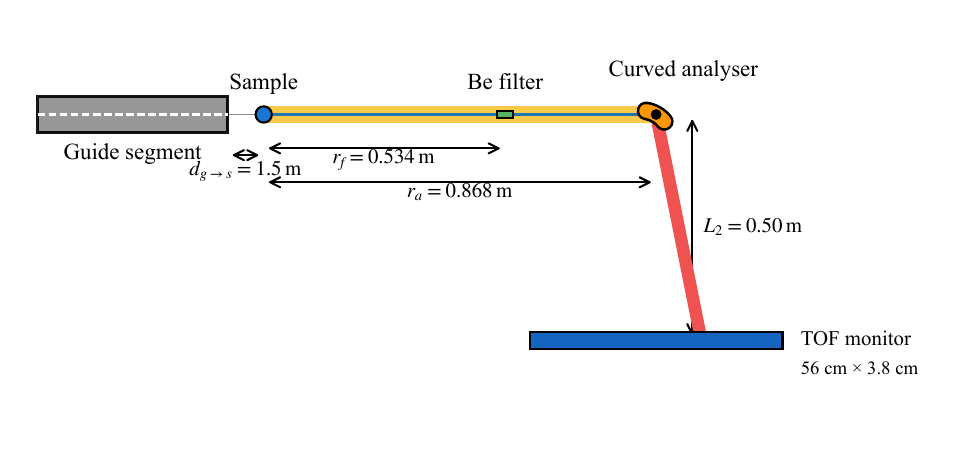}
        \par
        \small (b)
    \end{minipage}

    \caption{Geometry of the FANTASTIC secondary spectrometer.
    (a) Top view. Neutrons scattered from the sample pass through the harmonic filters before reaching the HOPG analyzer array. The analyzers are arranged around the sample at a radius $r_a=0.868$~m, while the filters are located at $r_f=0.534$~m.
    (b) Side view of a single secondary-spectrometer channel. Scattered neutrons pass through the harmonic filter and are reflected and vertically focused by the curved HOPG analyzer onto the position-sensitive ${}^3$He detector tube located $L_2=0.50$~m below the analyzer.}
    \label{fig:secondary_spectrometer}
\end{figure*}

Fig.~\ref{fig:secondary_spectrometer} shows the general layout of the secondary spectrometer in the horizontal (a) and vertical (b) planes. In the horizontal plane, the analyzers are distributed around the sample to cover a broad range of scattering angles, with harmonic filters placed upstream of the analyzer bank. In the vertical plane, each curved analyzer focuses the scattered neutrons toward its corresponding detector tube pair. The following subsections describe the individual components and their purpose.










\subsection{Sample station and environment}
The sample station is designed to provide precise sample positioning while remaining compatible with a wide range of sample environments. It includes three translation stages with $\pm20~\mathrm{mm}$ travel, a full $360^\circ$ rotation stage, and two $\pm5^\circ$ goniometers for fine angular alignment. The stage assembly is non-magnetic to ensure compatibility with high-field magnets and their stray fields.

The instrument is designed to accommodate sample environments over a broad temperature range, from approximately $30~\mathrm{mK}$ using dilution-refrigerator inserts up to $800~\mathrm{K}$ using high-temperature furnaces. Standard cryogenic environments cover the range $1.5<T<300~\mathrm{K}$, allowing measurements from low temperatures to room temperature without changing the overall sample-station geometry. A sample access diameter of about $50~\mathrm{mm}$ is maintained to ensure compatibility with commonly used cryostats and inserts.

For experiments requiring an applied magnetic field, a vertical split-pair magnet providing fields up to $10~\mathrm{T}$ is foreseen. The magnet has a $50~\mathrm{mm}$ bore, a field homogeneity better than $2\%$ over a $10~\mathrm{mm}$-diameter spherical volume, and an angular aperture of approximately $120^\circ\times5^\circ$ in the horizontal and vertical directions, respectively. The bore can accommodate a variable-temperature insert covering $1.5<T<300~\mathrm{K}$ and remains compatible with dilution-refrigerator inserts for sub-kelvin measurements.

\subsection{Collimator}

The FANTASTIC collimation system consists of two stages: a radial collimator located between the sample and the analyzer array, and a second collimator placed between the analyzers and the detectors. Its main purpose is to reduce the detector background by suppressing neutrons that do not follow the intended sample--analyzer--detector path.

\begin{figure}[!htbp]
\centering
\includegraphics[width=0.5\linewidth]{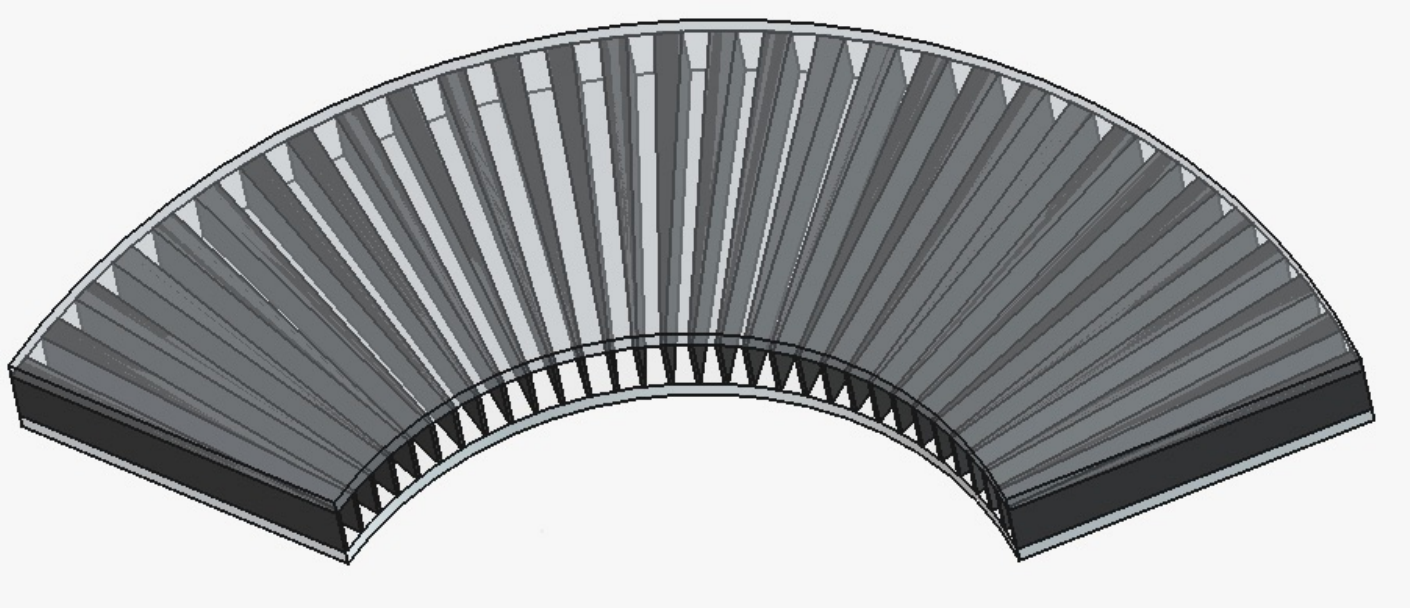}
\caption{Geometry of the radial collimator located between the sample and the analyzer array.}
\label{fig:radial_collimator}
\end{figure}

A significant contribution to the background can originate from scattering within the sample environment. To reduce this contribution, a coarse radial collimator is installed between the sample and the analyzer array, as shown in Fig.~\ref{fig:radial_collimator}. The collimator consists of absorbing blades arranged in a fan geometry and oriented toward the sample position. It defines the angular acceptance of each analyzer channel and limits the neutrons reaching a given analyzer to those originating from the sample region.

The radial collimator has an inner radius of $300~\mathrm{mm}$, providing sufficient space for large sample environments, and an outer radius of $800~\mathrm{mm}$. The opening of each channel increases from $24.6~\mathrm{mm}$ at the inner radius to $29.2~\mathrm{mm}$ at the outer radius. With this geometry, scattering contributions originating more than approximately $25~\mathrm{mm}$ from the sample position are screened at the analyzer plane. The collimator also reduces cross-talk between neighboring analyzer channels by keeping the scattered beams angularly separated. The mechanical structure is made of aluminum and covered with a $1~\mathrm{mm}$ layer of absorbing material.

\begin{figure}[!htbp]
\centering
\includegraphics[width=0.5\linewidth]{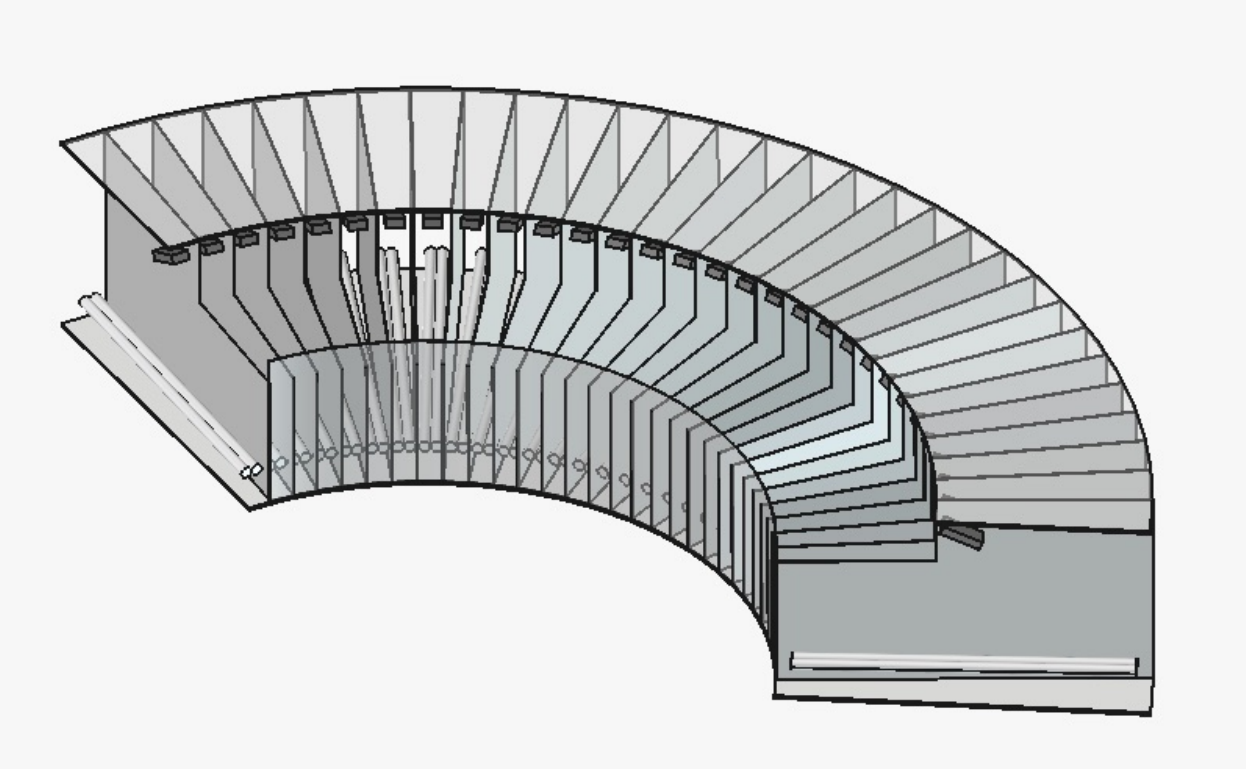}
\caption{Geometry of the collimator located between the analyzer and the detector.}
\label{fig:detector_collimator}
\end{figure}

A second collimator is positioned between each analyzer and its corresponding detector, as shown in Fig.~\ref{fig:detector_collimator}. After reflection from the analyzer, the neutron beam retains a finite angular spread. This collimator restricts the accepted neutron trajectories, suppressing unwanted neutron transmission between adjacent channels and therefore reducing cross-talk between neighboring analyzer-detector pairs.

\subsection{Analyzer System}\label{sec:ana_system}

At a distance of $86.8~\mathrm{cm}$ from the sample position, the secondary spectrometer is equipped with an array of 30 vertically curved analyzers made of highly oriented pyrolytic graphite (HOPG). The analyzers have dimensions of $30 \times 70~\mathrm{mm}^2$ (width $\times$ height), corresponding to geometric angular acceptances of approximately $2.0^\circ$ and $4.6^\circ$ in the horizontal and vertical scattering planes, respectively. The analyzers are positioned at $4^\circ$ intervals in the horizontal scattering plane and aligned with the corresponding channels of the radial collimator, so that neutrons transmitted through a given channel are directed toward the associated analyzer. The HOPG(002) reflection is used, with an interplanar spacing of $d=3.355~\text{\AA}$ and a mosaicity of $30$~arcmin ($0.5^\circ$). The complete analyzer array spans $120^\circ$, corresponding to an effective angular coverage of approximately $60^\circ$ in the horizontal plane.
Each analyzer is segmented vertically into $10~\mathrm{mm}$-high elements in order to approximate the required curvature. The analyzers can also be rotated, allowing different final wavelengths, $\lambda_f$, to be selected according to Bragg's law. This provides flexibility in the choice of final neutron energy without requiring a change in the overall detector geometry.

The vertical curvature of the analyzers focuses the scattered neutron beam onto the detector and increases the detected intensity. For a given analyzer angle, the required radius of curvature is determined by the focusing condition~\cite{Schober2009}

\begin{equation}
\frac{1}{Z_1}+\frac{1}{Z_2}=\frac{2\sin\theta_a}{R_V},
\label{eq:analyzer_focusing}
\end{equation}

where $Z_1$ is the sample-to-analyzer distance, $Z_2$ is the analyzer-to-detector distance, $\theta_a$ is the analyzer Bragg angle, and $R_V$ is the vertical radius of curvature.

Since the analyzer angle changes when selecting a different $\lambda_f$, the optimum focusing condition in Eq.~\eqref{eq:analyzer_focusing} also changes. In the present instrument design, the analyzer curvature is fixed and optimized for $\lambda_f=4.2~\text{\AA}$. This choice provides the best focusing around the nominal operating condition while maintaining acceptable performance over the accessible range of final wavelengths.

\clearpage

\subsection{Detector System}

The detector system consists of 60 position-sensitive ${}^3$He tubes arranged in pairs, with two tubes associated with each analyzer channel. The detectors are positioned at a fixed analyzer-to-detector distance, $L_{\mathrm{analyzer-detector}}$, and are oriented radially with respect to the sample position. Each tube has a diameter of $3.8~\mathrm{cm}$ and an active length of $56~\mathrm{cm}$.

When the analyzers are rotated to select different final wavelengths, the reflection angle changes and the neutron beam is displaced along the detector. The tube length is therefore chosen to ensure that the reflected beam remains within the active detector area over the different $\lambda_f$ configurations, allowing several final wavelengths to be accessed without repositioning the detectors.

Position-sensitive detection also provides a useful means of estimating the background. For a given $\lambda_f$, the reflected signal is expected within a well-defined region along the detector tube. Counts recorded outside this region can therefore be used to estimate the local background contribution. This background estimate can then be subtracted from the signal region during data reduction, improving the reconstructed signal-to-background ratio.

\subsection{Harmonic Filters}
Spectroscopy is affected by higher-order wavelength contamination in both the incident and scattered beams. A similar issue arises in indirect-geometry time-of-flight spectrometers along the scattered flight path toward the detector. If not sufficiently suppressed, these higher-order contributions can introduce spurious intensity in the reconstructed $(Q,\hbar\omega)$ space. In FANTASTIC, this contamination arises from higher-order Bragg reflections in the HOPG analyzers, which reflect neutrons with wavelengths $\lambda_f/2$, $\lambda_f/4$, and higher harmonics toward the detectors, in addition to neutrons with the selected final wavelength $\lambda_f$.

Two possible solutions were considered for FANTASTIC: a cooled beryllium (Be) filter and a graphite filter. A Be filter provides a natural wavelength cutoff around $3.96~\text{\AA}$. Neutrons with shorter wavelengths can satisfy the Bragg condition in polycrystalline Be and are scattered out of the transmitted beam, whereas longer-wavelength neutrons are transmitted. Cooling the filter reduces thermal diffuse scattering and improves the transmission in the useful wavelength range.

\begin{figure}[!htbp]
\centering
\includegraphics[width=0.5\linewidth]{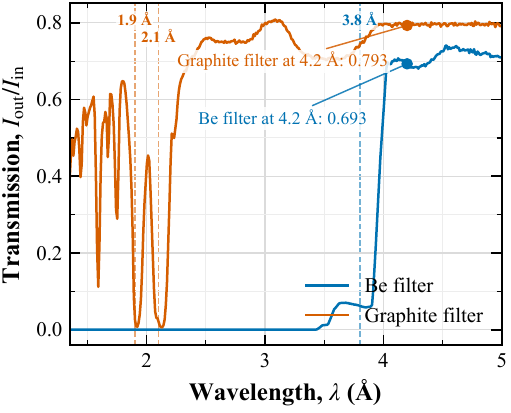}
\caption{Transmission curves of beryllium (in blue) and HOPG (in orange) filters for the FANTASTIC geometry.}
\label{fig:transmission}
\end{figure}

Graphite filters operate differently. The graphite crystals are oriented so that selected wavelength components satisfy the Bragg condition and are scattered out of the beam. The resulting filtering is therefore much more wavelength selective than for Be. In the present instrument configuration, the relevant higher-order contributions are associated with the wavelength settings around $\lambda_f = 1.6$, $2.4$, $3.8$, and $4.2~\text{\AA}$. The simulated transmission of the two filters is shown in Fig.~\ref{fig:transmission}. At the nominal final wavelength of $\lambda_f = 4.2~\text{\AA}$, the Be filter has a transmission of $69\%$, while the graphite filter has a transmission of $79\%$.

Both approaches are suitable for the instrument, but they offer different compromises between wavelength rejection and useful transmitted flux. Their filtering mechanisms follow the established wavelength-dependent behavior of beryllium and pyrolytic graphite neutron filters~\cite{IUCrNeutronTechniques2006}. The final choice will therefore also depend on the required operating range and practical considerations such as cooling, mechanical integration, and ease of operation.

Alternatively, the instrument could be operated without a harmonic filter by restricting the incident wavelength band to $\lambda_i > \lambda_f/2$ (e.g., $2.2$--$4.2~\text{\AA}$ for $\lambda_f=4.2~\text{\AA}$). Removing the filter increases the counting rate by eliminating transmission losses. Although this approach restricts the accessible $(Q,\hbar\omega)$ space, it enables operation at shorter final wavelengths that would otherwise be strongly attenuated by the filter.
\clearpage

\subsection{\texorpdfstring{Coverage of the $(Q,\hbar\omega)$ space}{Coverage of the (Q, hbar omega) space}} \label{sqw}

The accessible momentum and energy transfers are constrained by conservation of energy and momentum, as expressed in Eq.~\eqref{eq:QE_kinematics}:
\begin{equation}
\begin{aligned}
\hbar\omega &= \frac{\hbar^2}{2m_n}(k_i^2-k_f^2),\\
Q^2 &= k_i^2+k_f^2-2k_i k_f\cos(2\theta),
\end{aligned}
\label{eq:QE_kinematics}
\end{equation}
where $k_i=2\pi/\lambda_i$ and $k_f=2\pi/\lambda_f$ are the magnitudes of the incident and final neutron wavevectors, respectively, $m_n$ is the neutron mass, and $2\theta$ is the scattering angle. For a point $(Q,\hbar\omega)$ to be experimentally accessible, the conditions in Eq.~\eqref{eq:QE_accessibility} must be satisfied:
\begin{equation}
\begin{aligned}
\lambda_{i,\min} &\leq \lambda_i \leq \lambda_{i,\max},\\
\lambda_f &= 2d_{002}\sin\theta_a,\\
2\theta &\in \mathcal{A}(\phi),
\end{aligned}
\label{eq:QE_accessibility}
\end{equation}
where $d_{002}$ is the interplanar spacing of the HOPG(002) analyzers, $\theta_a$ is the analyzer Bragg angle, and $\mathcal{A}(\phi)$ denotes the angular acceptance of the analyzer system at rotation angle $\phi$.

\begin{figure}[!htbp]
    \centering
    \includegraphics[width=0.5\linewidth]{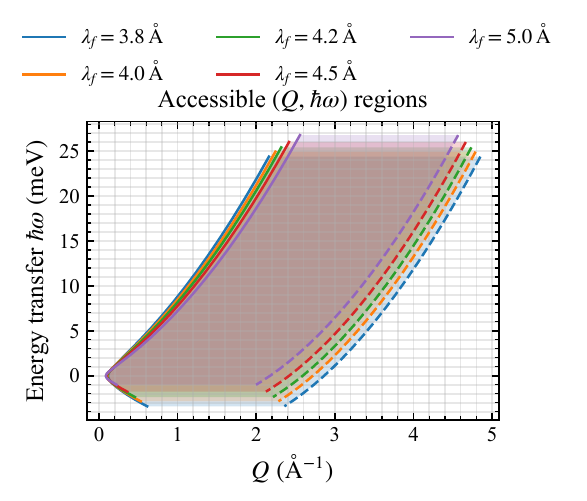}
    \caption{Coverage of the $(Q,\hbar\omega)$ space for the default analyzer configuration.}
    \label{fig:sqw_default}
\end{figure}

Therefore, the accessible $(Q,\hbar\omega)$ phase space is determined by the incident wavelength band, the analyzers' angular coverage, and the selected final wavelength, $\lambda_f$. Different final wavelengths provide access to different regions of $(Q,\hbar\omega)$ space. As illustrated in Fig.~\ref{fig:sqw_default}, increasing $\lambda_f$ shifts the accessible energy-transfer range and extends the accessible $Q$ range, whereas shorter final wavelengths provide a different, more restricted range. The major motivation for using longer final wavelength is that it provides better energy resolution at the expense of neutron flux, as illustrated in Fig.~\ref{fig:e_res_lambda}.

\begin{figure}[!htbp]
    \centering
    \includegraphics[width=0.5\linewidth]{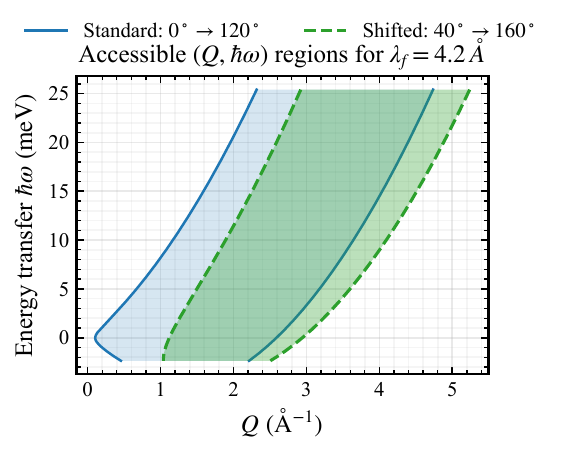}
    \caption{Coverage of the $(Q,\hbar\omega)$ space for the analyzer system in its default position and after rotation by $+40^\circ$.}
    \label{fig:sqw_40}
\end{figure}

The analyzer array has a cumulative angular coverage of approximately $60^\circ$, with gaps in $(Q,\hbar\omega)$ space at any given angular position. These gaps can be filled by combining measurements at the initial position and after a $+2^\circ$ rotation of the entire analyzer bank. In addition, the assembly can be rotated in the horizontal plane by up to $+40^\circ$ to extend the accessible $Q$ range towards higher values. Across its positions, the assembly covers a total angular range of up to $160^\circ$. Fig.~\ref{fig:sqw_40} compares the accessible regions before and after a $+40^\circ$ rotation of the analyzer assembly.

\begin{figure*}[!htbp]
    \centering
    \includegraphics[width=0.5\textwidth]{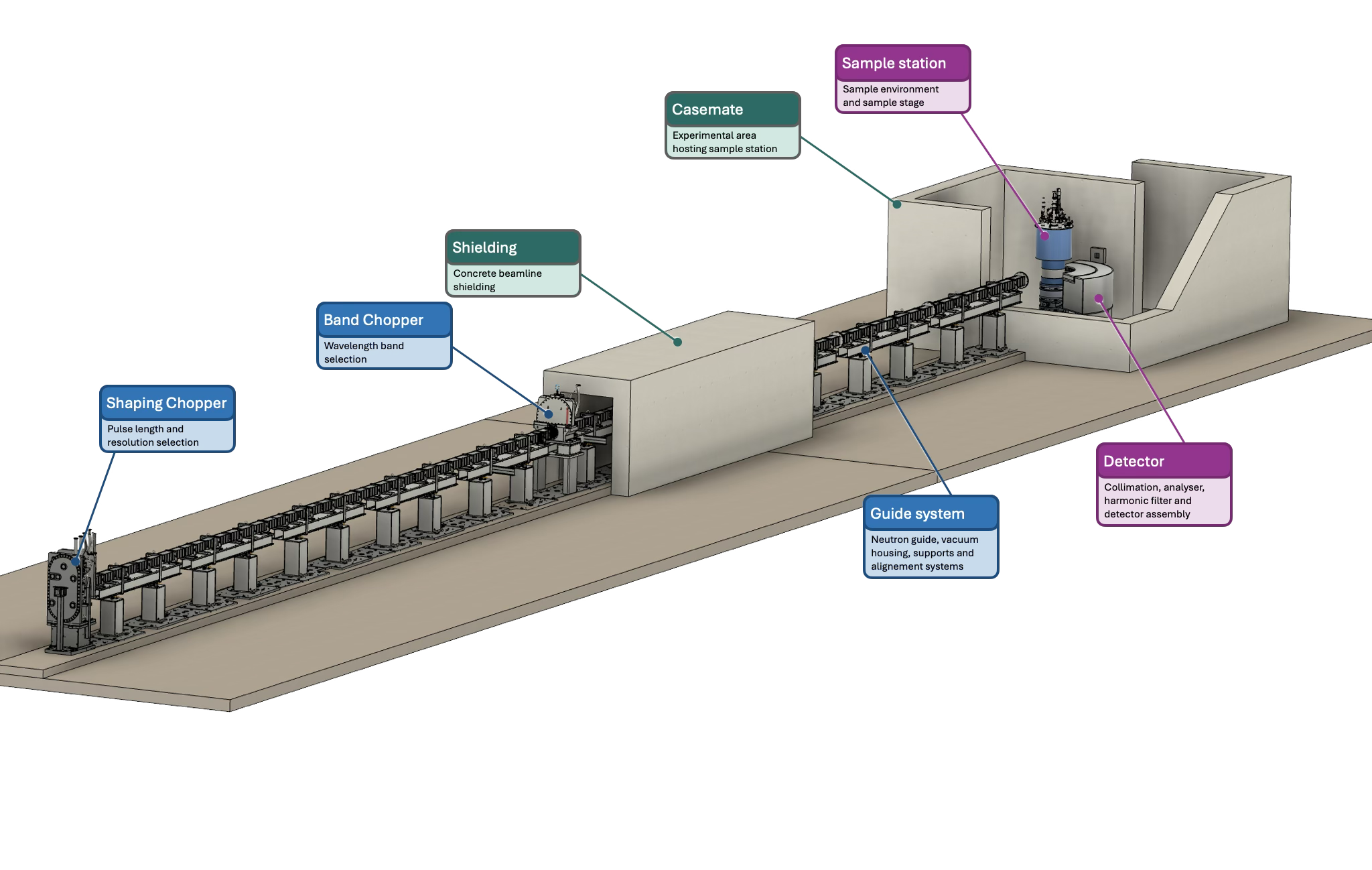}
    \caption{Overview of the FANTASTIC spectrometer, including the neutron guide, choppers, shielding, sample station, and detector assembly.}
    \label{fig:fantastic_cad}
\end{figure*}

An overview of the FANTASTIC spectrometer is shown in Fig.~\ref{fig:fantastic_cad}.

\newpage

\section{The digital twin approach} \label{sec:digital_twin}
A digital twin is a detailed virtual representation of a physical instrument that reproduces its geometry and components through numerical simulations. In neutron scattering instrumentation, the digital twin approach makes it possible to study and optimize instrument performance prior to construction.

For the FANTASTIC spectrometer, the digital twin was developed using the Monte Carlo ray-tracing package McStas~\cite{mcstas}. The model includes the neutron guide system, the chopper cascade, the divergence slits, the harmonic filters, the analyzer array, and the detectors.

The digital twin is used to evaluate important instrument characteristics, including neutron flux at the sample position, divergence, and energy resolution. It provides a direct connection between instrument design and data analysis. Simulated datasets can be processed using the same reduction and visualization workflows as future experimental data.

\subsection{Data treatment and validation}

The NeXus~\cite{nexus} file format was adopted for efficient storage and processing of the simulated time-of-flight (TOF) data. Data-reduction scripts read the NeXus files, calculate $(\hbar\omega, \mathbf{Q})$, and perform binning, histogramming, and visualization. The workflow uses Python packages such as \textit{pandas}~\cite{pandas} and \textit{Scipp}~\cite{scipp,Heybrock2020Scipp} for data handling and computation, and \textit{Plopp}~\cite{plopp} for visualization. Dedicated scripts process powder data in $(\hbar\omega, Q)$ and single-crystal data in $(\hbar\omega, Q_x, Q_y, Q_z)$, including transformations using the UB matrix formalism~\cite{Savici2022TOFReduction}, where $U$ describes the crystal orientation relative to the instrument and $B$ is determined by the crystal lattice parameters and defines the reciprocal-lattice geometry.

The accuracy of the data-reduction workflow is critical to the digital twin. The full chain, from TOF recording to energy and momentum reconstruction, including geometric corrections and UB-matrix transformations, must be verified against well-defined reference cases. We validated the workflow using benchmark samples from the McStas component library, allowing direct comparison between the simulated input signal and the reconstructed output.
Two representative cases are considered:
\begin{itemize}

\item  A tabulated coherent dynamic structure factor $S(Q,\hbar\omega)$ of liquid ${}^4$He (\texttt{He4\_liq\_coh.sqw}). This scattering model describes the characteristic excitations of superfluid helium and was employed to validate the reconstruction of the $(Q,\hbar\omega)$ scattering intensity.

\item A simplified phonon model (\texttt{Phonon\_simple}~\cite{phonon}), used to verify the correct reconstruction of dispersion relations in reciprocal space.
\end{itemize}

\subsubsection{Isotropic inelastic scattering}
The data-reduction workflow was verified using a coherent liquid helium-4 scattering map (\texttt{He4\_liq\_coh.sqw}). The simulated detector response was processed through the complete reconstruction procedure to recover the scattering intensity in $(Q,\hbar\omega)$ space.

\begin{figure}[!htbp]
    \centering
    \includegraphics[width=0.5\linewidth]{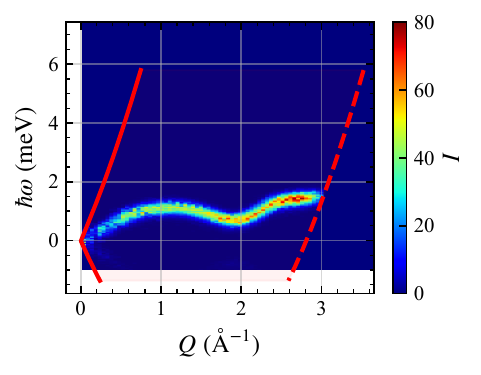}
    \caption{Reconstructed ${}^4$He scattering map obtained from the simulated instrument output. The accessible $(Q,\hbar\omega)$ region of FANTASTIC is overlaid.}
    \label{fig:SQW_powder}
\end{figure}

Fig.~\ref{fig:SQW_powder} shows the reconstructed ${}^4$He scattering map. The accessible $(Q,\hbar\omega)$ region for the incident wavelength band $2.8<\lambda_i<5~\text{\AA}$ is overlaid. The expected ${}^4$He excitation features are recovered within this region, providing a consistency check of the $(Q,\hbar\omega)$ reconstruction for this simulated benchmark.

\subsubsection{Phonon dispersion}

The data-reduction workflow was further verified using an inelastic single-crystal sample simulated with the McStas \texttt{Phonon\_simple} component~\cite{mcstas_components}. The model describes a face-centered cubic (FCC) lattice with a single acoustic phonon branch within a simplified lattice-dynamics framework, assuming nearest-neighbor interactions and one atom per primitive cell.

The phonon dispersion is described by
\begin{equation}
    \hbar\omega(\mathbf{q}) =
    \sqrt{\frac{c^2}{a^2}\left(12-J(\mathbf{q})\right)},
    \label{eq:phonon_dispersion}
\end{equation}

\begin{figure*}[!htbp]
    \centering

    \begin{minipage}[t]{0.37\textwidth}
        \centering
        \includegraphics[width=\linewidth]{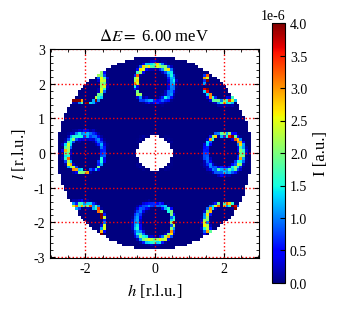}
        \par
        \textit{(a) Constant-energy slice in the $(H,L)$ plane at $\hbar\omega=6~\mathrm{meV}$.}
    \end{minipage}%
    \hfill
    \begin{minipage}[t]{0.30\textwidth}
        \centering
        \includegraphics[width=\linewidth]{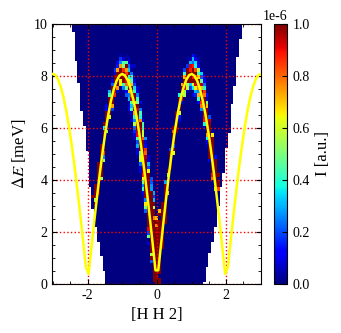}
        \par
        \textit{(b) Reconstructed dispersion along $[HH\,2]$. The theoretical dispersion is shown in yellow.}
    \end{minipage}%
    \hfill
    \begin{minipage}[t]{0.30\textwidth}
        \centering
        \includegraphics[width=\linewidth]{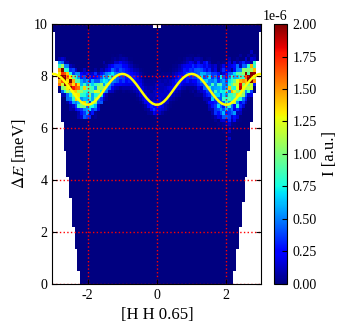}
        \par
        \textit{(c) Reconstructed dispersion along $[HH\,0.65]$. The theoretical dispersion is shown in yellow.}
    \end{minipage}

    \caption{Verification of the single-crystal phonon reconstruction using the \texttt{Phonon\_simple} model.}
    \label{fig:phonon}
\end{figure*}

where $a$ is the lattice parameter and $c$ is the sound-velocity parameter, expressed in energy--length units in the McStas model. The function $J(\mathbf{q})$ accounts for the lattice geometry and nearest-neighbor interactions and is expressed as a sum of cosine terms consistent with the symmetry of the FCC lattice.

The default parameters corresponding to a lead (Pb) sample were used in Eq.~\eqref{eq:phonon_dispersion}, with a lattice parameter $a=4.95~\text{\AA}$, atomic mass $M=207.2~\text{amu}$, and $c=10~\mathrm{meV}\cdot\text{\AA}$.

Fig.~\ref{fig:phonon} shows the reconstructed phonon scattering in reciprocal and energy space. The constant-energy slice at $\hbar\omega=6~\mathrm{meV}$ in the $(H,L)$ plane shows rings of phonon intensity around reciprocal-lattice positions. The energy-dependent cuts along $[HH\,0.65]$ and $[HH\,2]$ show that the theoretical dispersion, overlaid in yellow, follows the reconstructed intensity maxima. This agreement confirms that the data-reduction workflow reproduces the simulated phonon dispersion.

\section{Resolution}
\subsection{Energy resolution}
The energy resolution can be expressed analytically using the error propagation method as
\begin{equation}
\sigma_{\hbar\omega}^{2}
= \sum_{x}
\left( \frac{\partial \hbar\omega}{\partial x} \right)^{2} \sigma_{x}^{2},
\label{eq:energy_error_propagation}
\end{equation}
where $x$ runs over the relevant independent variables.

Four main contributions to the energy resolution can be identified: (i) the uncertainty in the neutron flight path due to the finite depth of the moderator and detector ($\sigma_L$), (ii) the analyzer mosaicity ($\sigma_d = \Delta d / d$), (iii) the time-of-flight uncertainty arising from the finite pulse length ($\sigma_t$), and (iv) the uncertainty in the final energy due to the angular acceptance of the analyzer ($\sigma_{E_f}$).

The contributions from $\sigma_L$ and $\sigma_d$ are assumed to be negligible compared to $\sigma_t$ and $\sigma_{E_f}$. Equation~\eqref{eq:energy_error_propagation} therefore reduces to
\begin{equation}
\sigma_{\hbar\omega}^{2}
= \left( \frac{\partial \hbar\omega}{\partial t} \right)^{2} \sigma_{t}^{2}
+ \left( \frac{\partial \hbar\omega}{\partial E_f} \right)^{2} \sigma_{E_f}^{2}.
\label{eq:energy_resolution}
\end{equation}

\begin{figure}[!htbp]
    \centering
    \includegraphics[width=0.5\linewidth,trim=0 0 0 18pt,clip]{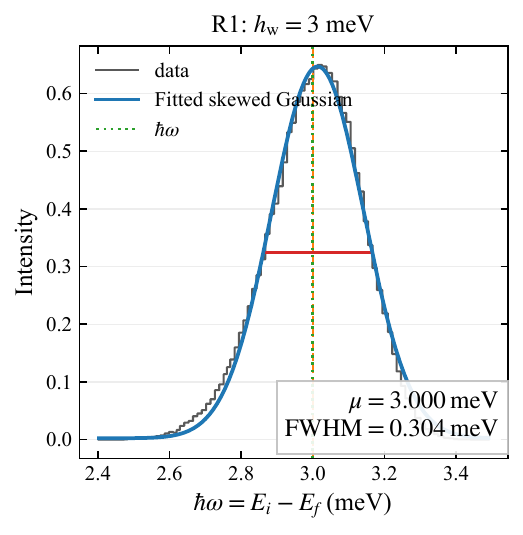}
    \caption{Skewed-Gaussian fit to the simulated energy-transfer profile at $\hbar\omega=3~\mathrm{meV}$. The fitted full width at half maximum (FWHM) is $0.377~\mathrm{meV}$.}
    \label{fig:skewed_gaussian_fit}
\end{figure}

To evaluate the energy resolution of the instrument with the digital twin, the simulation requires a known energy transfer, $\hbar\omega$. This was provided by the McStas \texttt{Tunnelling\_sample} component, where the value of $\hbar\omega$ is controlled through the \texttt{E\_tun} parameter. For each selected value of $\hbar\omega$, the simulated time-of-flight distribution recorded at the detector was converted to energy transfer using the standard data-reduction procedure. The resulting energy-transfer profile was then fitted with a skewed Gaussian to determine its characteristic width, as shown in Fig.~\ref{fig:skewed_gaussian_fit}. Repeating this procedure over a range of imposed energy transfers provided the energy-resolution function of the instrument.

\begin{figure}[!htbp]
    \centering
    \includegraphics[width=0.5\linewidth]{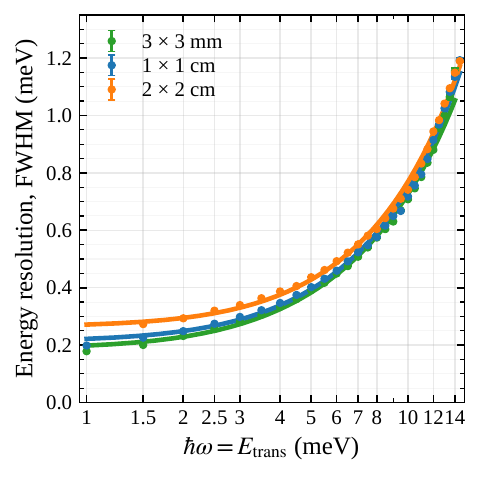}
    \caption{Simulated energy resolution (FWHM) as a function of energy transfer for cylindrical samples with equal diameters and heights of \(3~\mathrm{mm}\), \(1~\mathrm{cm}\), and \(2~\mathrm{cm}\).}
    \label{fig:resolution_sample_size}
\end{figure}

FANTASTIC is designed to enable measurements on single-crystal samples with volumes up to \(20\times20\times20~\mathrm{mm}^3\). Since large samples introduce an additional geometrical contribution to the uncertainty in the final neutron energy, \(\sigma_{E_f}\), the energy resolution was evaluated in the high-flux configuration for cylindrical samples with equal diameters and heights of \(3~\mathrm{mm}\), \(1~\mathrm{cm}\), and \(2~\mathrm{cm}\), as shown in Fig.~\ref{fig:resolution_sample_size}. In general, increasing the sample size degrades the energy resolution. However, this contribution becomes negligible at high energy transfers, where the overall resolution is dominated by the pulse-length contribution. At very low energy transfers, reducing the sample dimensions below approximately \(1~\mathrm{cm}\) provides only limited further improvement, as the resolution in this regime is increasingly influenced by the incident-beam divergence.

\begin{figure}[!htbp]
    \centering
    \includegraphics[width=0.5\linewidth]{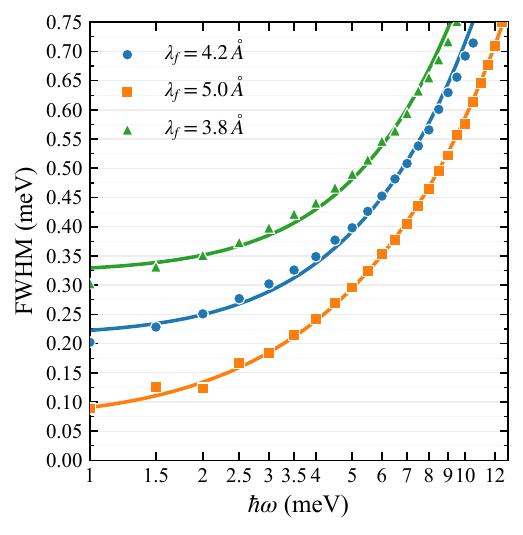}
    \caption{Energy-resolution functions for three final wavelengths in the high-flux configuration: $3.8~\text{\AA}$ (green), $4.2~\text{\AA}$ (blue), and $5.0~\text{\AA}$ (orange).}
    \label{fig:e_res_lambda}
\end{figure}

As discussed in Sec.~\ref{sec:ana_system}, the analyzers can be rotated to select different final wavelengths. Since neutron energy scales with the inverse square of wavelength, increasing the final wavelength, $\lambda_f$, reduces the final neutron energy, $E_f$. For a fixed timing uncertainty, the propagated energy uncertainty scales as $\sigma_E \propto E^{3/2}\sigma_t/L$. Lower final energies are therefore less sensitive to a given timing uncertainty, and larger $\lambda_f$ values result in narrower energy-resolution functions. Fig.~\ref{fig:e_res_lambda} shows the simulated functions for $\lambda_f=3.8$, $4.2$, and $5.0~\text{\AA}$ in the high-flux configuration.

\begin{figure}[!htbp]
    \centering
    \includegraphics[width=0.5\linewidth]{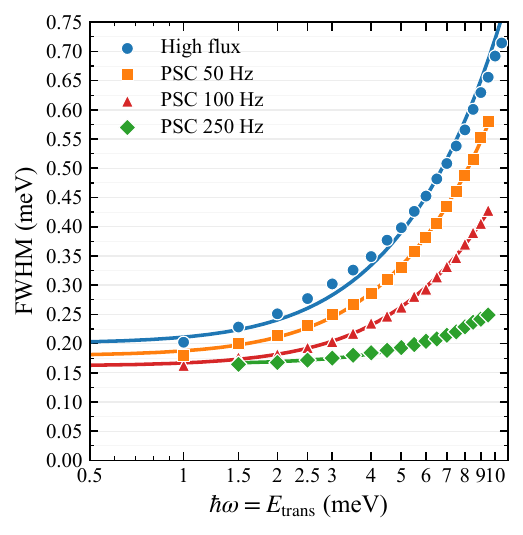}
    \caption{Energy-resolution functions for the high-flux configuration and for PSC frequencies of 50, 100, and 250~Hz.}
    \label{fig:e_res_psc}
\end{figure}

The pulse length, $\sigma_t$, is the largest contribution to the energy resolution in Eq.~\eqref{eq:energy_resolution}. It can be reduced by operating the instrument in the high-resolution configuration. Fig.~\ref{fig:e_res_psc} compares the energy-resolution functions at PSC rotation frequencies of 50, 100, and 250~Hz with the high-flux configuration. The resolution improves as the PSC frequency increases.

To investigate the dependence of energy resolution on scattering angle, we used the \texttt{Incoherent\_Sqw} sample to generate a synthetic input with horizontal lines in $(Q,\hbar\omega)$ space spaced by $0.5~\mathrm{meV}$. We then took vertical cuts at fixed momentum transfer, producing energy peaks at different $Q$ values.
The full width at half maximum (FWHM) of these peaks was extracted and compared across the $Q$ range. The results indicate that the dependence of the energy resolution on $Q$ is negligible, with variations on the order of $\Delta_{\mathrm{FWHM}} \approx 50\,\mu\mathrm{eV}$.

\clearpage
\subsection{Q resolution}

\begin{figure}[!htbp]
    \centering
    \includegraphics[width=0.5\linewidth]{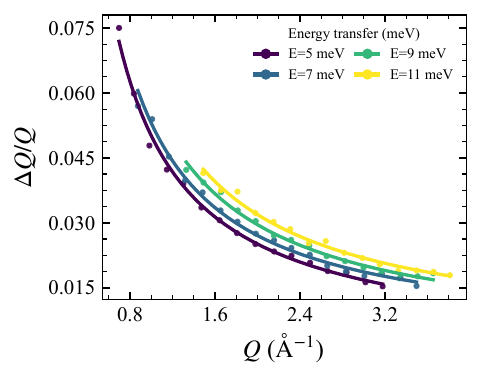}
    \caption{Relative momentum-transfer resolution ($\Delta Q/Q$) as a function of $Q$ for different energy transfers, with the divergence slits fully open.}
    \label{fig:q_res_hw}
\end{figure}

\begin{figure}[!htbp]
    \centering
    \includegraphics[width=0.5\linewidth]{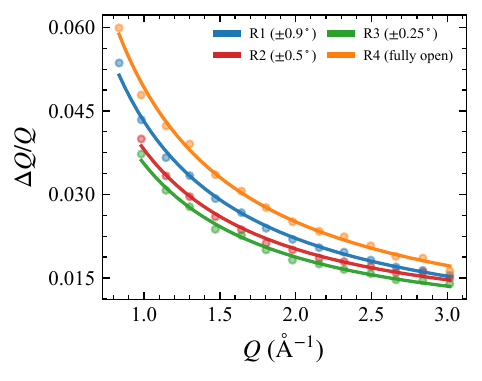}
    \caption{Relative momentum-transfer resolution ($\Delta Q/Q$) for different divergence-slit configurations at $\hbar\omega=5~\mathrm{meV}$.}
    \label{fig:q_res_jaws}
\end{figure}

The $Q$ resolution can be estimated by propagating the uncertainties in the variables that determine the momentum-transfer vector in Eq.~\eqref{eq:momentum_transfer}. Following the approach of Krighaar \textit{et al.}~\cite{Krighaar2026BIFROSTVirtualExperiments}, we write
\begin{equation}
\mathbf{Q} = \mathbf{k}_i - \mathbf{k}_f,
\label{eq:momentum_transfer}
\end{equation}
and estimate the variance of its magnitude as
\begin{equation}
\sigma^2_{|\mathbf{Q}|}
=
\sum_j
\left(
\frac{\partial |\mathbf{Q}|}{\partial x_j}
\right)^2
\sigma^2_{x_j},
\label{eq:momentum_resolution}
\end{equation}
where $x_j$ in Eq.~\eqref{eq:momentum_resolution} represents the relevant instrumental variables, including the incident divergence, scattering angle, analyzer angle, and time of flight.
We also evaluated the $Q$ resolution using the \texttt{Incoherent\_Sqw} sample, configured with vertical lines in $(Q,\hbar\omega)$ space. Horizontal cuts at fixed energy transfer yield peak profiles from which the $Q$ resolution can be determined. The width of the $Q$-resolution function increases with energy transfer. Fig.~\ref{fig:q_res_hw} shows the corresponding relative resolution, $\Delta Q/Q$.
As discussed in Sec.~\ref{jaws}, divergence slits limit the horizontal divergence at the sample and can therefore improve the $Q$ resolution. Fig.~\ref{fig:q_res_jaws} compares the resolution for several slit configurations.

\section{Possible upgrades: Multiplexing of the secondary spectrometer}

Multiplexing of the secondary spectrometer is a proposed upgrade to FANTASTIC in order to increase its measurement efficiency by allowing several final neutron energies to be analyzed simultaneously. Two approaches are being considered. Discrete multiplexing, as implemented in CAMEA and BIFROST, uses multiple analyzer arrays, each selecting a different final energy~\cite{Groitl2016CAMEA,ToftPetersen2025BIFROST}. Alternatively, continuous multiplexing, as demonstrated by the MARMOT~\cite{ILL2025MARMOT} concept recently installed on ThALES at the Institut Laue--Langevin (ILL), uses stacks of bent silicon crystals to analyze a continuous range of final energies.

\section{Conclusion}

We have presented the conceptual design and digital-twin implementation of FANTASTIC, an indirect-geometry time-of-flight spectrometer for the ICONE high-resolution target station. The instrument combines a flexible primary spectrometer for controlling wavelength range, pulse duration, and beam divergence with a secondary spectrometer based on vertically focusing HOPG analyzers and position-sensitive ${}^3$He detectors. The design also incorporates dedicated collimation, harmonic filtering, and a versatile sample station compatible with a broad range of experimental environments.

The McStas digital twin provides a common framework for studying the instrument before construction, from neutron transport to the reconstruction of energy and momentum transfer. It also allows the data-reduction workflow to be developed in parallel with the instrument design, which should facilitate future commissioning and operation.

As part of the ICONE project, FANTASTIC is intended to extend the spectroscopy capabilities of a compact accelerator-driven neutron source and to provide a flexible platform for inelastic neutron-scattering experiments. The instrument is designed to address a broad range of condensed matter studies, including magnetic excitations, phonons, and coupled spin--lattice dynamics, while making efficient use of the neutron flux available at the high-resolution target station.

FANTASTIC is expected to offer a performance comparable to that of existing multiplexed neutron spectrometers, such as CAMEA at the SINQ spallation source. A more detailed study of the instrument's performance, based on a comparison of virtual experiments on FANTASTIC with simulations and experimental data from other instruments, will be presented in a forthcoming publication.

\raggedbottom
\makeatletter
\let\originalstartsection\@startsection
\renewcommand{\@startsection}[6]{%
    \originalstartsection{#1}{#2}{#3}{12pt}{8pt}{#6}}
\makeatother

\section{Acknowledgments}

This work was partly supported by the CEA and the CNRS as part of the preparation of the Technical Design Report for the ICONE facility. The authors would like to thank Sylvain Petit for valuable discussions, feedback on the FANTASTIC instrument design, and his review of the preliminary design.

\section*{Author Declarations}

\subsection{Data availability}
The McStas digital twin of FANTASTIC and the associated data reduction routines are publicly available in the \href{https://github.com/kkaryos/FANTASTIC_icone}{FANTASTIC GitHub repository}. The data supporting the findings of this study are available from the corresponding author upon reasonable request.

\subsection{Conflict of Interest}
The authors have no conflicts to disclose.
\clearpage
\section{References}
\bibliography{references}

@article{icone1,
  author  = {Ott, Fr{\'e}d{\'e}ric and Darpentigny, Jacques and Annigh{\"o}fer, Burkhard and Paulin, Mariano Andr{\'e}s and Meuriot, Jean-Louis and Menelle, Alain and Sellami, Nadia and Schwindling, J{\'e}r{\^o}me},
  title   = {{ICONE} -- Towards a French {HiCANS} Neutron Source for materials science and industry},
  journal = {EPJ Web of Conferences},
  volume  = {286},
  pages   = {02001},
  year    = {2023},
  doi     = {10.1051/epjconf/202328602001}
}

@article{Zakalek2025HiCANS,
  author  = {Zakalek, P. and Gutberlet, T. and Br{\"u}ckel, Th.},
  title   = {Neutron sources for large scale user facilities: The potential of high current accelerator-driven neutron sources},
  journal = {Progress in Particle and Nuclear Physics},
  volume  = {142},
  pages   = {104163},
  year    = {2025},
  doi     = {10.1016/j.ppnp.2025.104163}
}

@book{Squires2012NeutronScattering,
  author    = {Squires, G. L.},
  title     = {Introduction to the Theory of Thermal Neutron Scattering},
  edition   = {3},
  publisher = {Cambridge University Press},
  year      = {2012},
  isbn      = {9781107644069}
}

@inproceedings{Akiba2019Optuna,
  author    = {Akiba, Takuya and Sano, Shotaro and Yanase, Toshihiko and Ohta, Takeru and Koyama, Masanori},
  title     = {{Optuna}: A Next-generation Hyperparameter Optimization Framework},
  booktitle = {Proceedings of the 25th ACM SIGKDD International Conference on Knowledge Discovery \& Data Mining},
  pages     = {2623--2631},
  year      = {2019},
  doi       = {10.1145/3292500.3330701}
}

@article{Savici2022TOFReduction,
  author  = {Savici, Andrei T. and Gigg, Martyn A. and Arnold, Owen and Tolchenov, Roman and Whitfield, Ross E. and Hahn, Steven E. and Zhou, Wenduo and Zaliznyak, Igor A.},
  title   = {Efficient data reduction for time-of-flight neutron scattering experiments on single crystals},
  journal = {Journal of Applied Crystallography},
  volume  = {55},
  number  = {6},
  pages   = {1514--1527},
  year    = {2022},
  doi     = {10.1107/S1600576722009645}
}

@article{Grenier2007QuantumMagnetism,
  author  = {Grenier, B. and Ziman, T.},
  title   = {Modern quantum magnetism by means of neutron scattering},
  journal = {Comptes Rendus Physique},
  volume  = {8},
  number  = {7--8},
  pages   = {717--736},
  year    = {2007},
  doi     = {10.1016/j.crhy.2007.09.016}
}

@article{MartinRodriguez2016EllipticGuides,
  author  = {Martin Rodriguez, Damian and DiJulio, Douglas and Bentley, P. M.},
  title   = {Systematic study on the performance of elliptic focusing neutron guides},
  journal = {Nuclear Instruments and Methods in Physics Research Section A: Accelerators, Spectrometers, Detectors and Associated Equipment},
  volume  = {808},
  pages   = {101--108},
  year    = {2016},
  doi     = {10.1016/j.nima.2015.11.057}
}

@incollection{IUCrNeutronTechniques2006,
  author    = {Anderson, I. S. and Brown, P. J. and Carpenter, J. M. and Lander, G. and Pynn, R. and Rowe, J. M. and Sch{\"a}rpf, O. and Sears, V. F. and Willis, B. T. M.},
  title     = {Neutron techniques},
  booktitle = {International Tables for Crystallography, Volume C: Mathematical, Physical and Chemical Tables},
  chapter   = {4.4},
  pages     = {430--487},
  publisher = {IUCr/Wiley},
  year      = {2006},
  doi       = {10.1107/97809553602060000594}
}

@article{Heybrock2020Scipp,
  author  = {Heybrock, Simon and Arnold, Owen and Gudich, Igor and Nixon, Daniel and Vaytet, Neil},
  title   = {{Scipp}: Scientific data handling with labeled multi-dimensional arrays for {C++} and {Python}},
  journal = {Journal of Neutron Research},
  volume  = {22},
  number  = {2--3},
  pages   = {169--181},
  year    = {2020},
  doi     = {10.3233/JNR-190131}
}

@misc{plopp,
  author       = {{Scipp contributors}},
  title        = {{Plopp}: Visualization library for {Scipp}},
  year         = {2026},
  howpublished = {\url{https://scipp.github.io/plopp/}},
  note         = {Accessed 2026-09-30}
}

@article{icone2,
  author  = {Wagner, Richard and Ott, Fr{\'e}d{\'e}ric and Darpentigny, Jacques},
  title   = {Using {OpenMC} in simulations of a low dimensional cold neutron moderator for the {ICONE} project},
  journal = {EPJ Web of Conferences},
  volume  = {302},
  pages   = {07011},
  year    = {2024},
  doi     = {10.1051/epjconf/202430207011}
}

@misc{McStasScript,
  author       = {Bertelsen, Mads},
  title        = {{McStasScript} Documentation: \texttt{mcstasscript}},
  year         = {2026},
  howpublished = {\url{https://mads-bertelsen.github.io/_autosummary/mcstasscript.html}},
  note         = {Accessed 2026-05-02}
}

@misc{optuna,
  author       = {{Optuna Contributors}},
  title        = {{Optuna}: A Hyperparameter Optimization Framework},
  year         = {2026},
  howpublished = {\url{https://optuna.readthedocs.io/en/v4.8.0/}},
  note         = {Documentation version 4.8.0. Accessed 2026-05-02}
}

@misc{scipp_tof,
  title        = {{Tof}: A simple tool to create time-of-flight chopper cascade diagrams},
  author       = {{Scipp contributors}},
  year         = {2025},
  howpublished = {\url{https://scipp.github.io/tof/}},
  note         = {Version 25.5.0. Accessed 2026-05-02}
}

@misc{scipp,
  title        = {{Scipp}: Multi-dimensional data arrays with labeled dimensions},
  author       = {{Scipp contributors}},
  year         = {2026},
  howpublished = {\url{https://scipp.github.io/}},
  note         = {Version 26.3.1. Accessed 2026-05-02}
}

@article{mcstas,
  author  = {Willendrup, Peter Kj{\ae}r and Lefmann, Kim},
  title   = {{McStas} (i): Introduction, use, and basic principles for ray-tracing simulations},
  journal = {Journal of Neutron Research},
  volume  = {22},
  number  = {1},
  pages   = {1--16},
  year    = {2020},
  doi     = {10.3233/JNR-190108}
}

@misc{mcstas_components,
  author       = {{McStas developers}},
  title        = {{McStas} Component Manual, version 3.8.4},
  year         = {2026},
  howpublished = {\url{https://mcstas.org/documentation/manual/mcstas-3.8.4-components.pdf}},
  note         = {Section 8.6, ``Phonon\_simple: A simple phonon sample''}
}

@inproceedings{pandas,
  author    = {McKinney, Wes},
  title     = {Data Structures for Statistical Computing in {Python}},
  booktitle = {Proceedings of the 9th Python in Science Conference},
  pages     = {56--61},
  year      = {2010},
  doi       = {10.25080/Majora-92bf1922-00a}
}

@article{nexus,
  author  = {K{\"o}nnecke, Mark and Akeroyd, Frederick A. and Bernstein, Herbert J. and Brewster, Aaron S. and Campbell, Stuart I. and Clausen, Bj{\o}rn and Cottrell, Stephen and Hoffmann, Jens Uwe and Jemian, Pete R. and M{\"a}nnicke, Daniel and Osborn, Ray and Peterson, Peter F. and Richter, Tobias and Suzuki, Jiro and Watts, Benjamin and Wintersberger, Eugen and Wuttke, Joachim},
  title   = {The {NeXus} data format},
  journal = {Journal of Applied Crystallography},
  volume  = {48},
  number  = {1},
  pages   = {301--305},
  year    = {2015},
  doi     = {10.1107/S1600576714027575}
}

@article{Krighaar2026BIFROSTVirtualExperiments,
  author  = {Krighaar, Kristine M. L. and Schack, Silas B. and Amin, Nicolai L. and Tucker, Gregory S. and Toft-Petersen, Rasmus and Lefmann, Kim},
  title   = {Characterization of the {BIFROST} Spectrometer Through Virtual Experiments},
  journal = {Quantum Beam Science},
  volume  = {10},
  number  = {4},
  pages   = {25},
  year    = {2026},
  doi     = {10.3390/qubs10040025}
}

@misc{faure2025mnf2,
  title         = {Altermagnetism revealed by polarized neutrons in {MnF}$_2$},
  author        = {Faure, Quentin and Bounoua, Dalila and Bal{\'e}dent, Victor and Gukasov, Arsen and Garlea, V. Ovidiu and Ribeiro, Afonso and Rau, Jeffrey G. and Petit, Sylvain and McClarty, Paul},
  year          = {2025},
  eprint        = {2509.07087},
  archivePrefix = {arXiv},
  primaryClass  = {cond-mat.str-el}
}

@incollection{Schober2009,
    author    = {Schober, Helmut},
    title     = {Neutron Scattering Instrumentation},
    booktitle = {Neutron Applications in Earth, Energy and Environmental Sciences},
    editor    = {Liang, Liyuan and Rinaldi, Romano and Schober, Helmut},
    series    = {Neutron Scattering Applications and Techniques},
    pages     = {37--104},
    year      = {2009},
    publisher = {Springer},
    doi       = {10.1007/978-0-387-09416-8_3}
}

@misc{phonon,
    author       = {Lefmann, Kim},
    title        = {{Phonon\_simple}: A Simple Phonon Sample},
    year         = {2004},
    howpublished = {McStas Component Library},
    url          = {https://www.mcstas.org/download/components/3.8.4/samples/Phonon_simple.html},
    note         = {Neutron ray-tracing sample component}
}

@article{Wagner2026ICONE,
    author  = {Wagner, Richard and Darpentigny, Jacques and Canovas, Benjamin and Hjira, Brahim and Ott, Fr{\'e}d{\'e}ric},
    title   = {Target--Moderator--Reflector design for the {ICONE} {HiCANS} source},
    journal = {Journal of Physics: Conference Series},
    volume  = {3339},
    number  = {1},
    pages   = {012010},
    year    = {2026},
    publisher = {IOP Publishing},
    doi     = {10.1088/1742-6596/3339/1/012010},
    url     = {https://doi.org/10.1088/1742-6596/3339/1/012010}
}

@article{Groitl2016CAMEA,
  author  = {Groitl, Felix and Graf, Dieter and Birk, Jonas Okkels
             and Mark{\'o}, M{\'a}rton and Bartkowiak, Marek and Filges, Uwe
             and Niedermayer, Christof and R{\"u}egg, Christian
             and R{\o}nnow, Henrik M.},
  title   = {{CAMEA}---A novel multiplexing analyzer for neutron spectroscopy},
  journal = {Review of Scientific Instruments},
  volume  = {87},
  number  = {3},
  pages   = {035109},
  year    = {2016},
  doi     = {10.1063/1.4943208}
}

@misc{ILL2025MARMOT,
  author       = {{Institut Laue-Langevin}},
  title        = {{MARMOT} in full swing},
  year         = {2025},
  month        = dec,
  howpublished = {ILL News, 15 December 2025},
  url          = {https://www.ill.eu/en/about-the-ill/news-and-events/news/marmot-at-full-swing/},
  note         = {Accessed 2026-11-12}
}

@article{Bewley2011LET,
    author = {Bewley, R. I. and Taylor, J. W. and Bennington, S. M.},
    title = {{LET}, a cold neutron multi-disk chopper spectrometer at {ISIS}},
    journal = {Nuclear Instruments and Methods in Physics Research Section A},
    year = {2011},
    volume = {637},
    number = {1},
    pages = {128--134},
    doi = {10.1016/j.nima.2011.01.173}
}

@article{ToftPetersen2025BIFROST,
    author = {Toft-Petersen, R. and Tucker, G. S. and Whitelegg, L. and Krighaar, K. M. L. and Gallo, T. and others},
    title = {{BIFROST}---An indirect geometry cold neutron spectrometer at the {European Spallation Source}},
    journal = {Review of Scientific Instruments},
    year = {2025},
    volume = {96},
    number = {4},
    pages = {043904},
    doi = {10.1063/5.0258847}
}

@article{Appel2018IN16B,
    author = {Appel, Markus and Frick, Bernhard and Magerl, Andreas},
    title = {A flexible high speed pulse chopper system for an inverted neutron time-of-flight option on backscattering spectrometers},
    journal = {Scientific Reports},
    year = {2018},
    volume = {8},
    pages = {13580},
    doi = {10.1038/s41598-018-31774-y}
}

@article{Schleger1997IN15,
    author = {Schleger, P. and Alefeld, B. and Barthelemy, J. F. and Ehlers, G. and Farago, B. and Giraud, P. and Hayes, C. and Kollmar, A. and Lartigue, C. and Mezei, F. and Richter, D.},
    title = {The long-wavelength neutron spin-echo spectrometer {IN15} at the {Institut Laue-Langevin}},
    journal = {Physica B: Physics of Condensed Matter},
    year = {1997},
    volume = {241--243},
    pages = {164--165},
    doi = {10.1016/S0921-4526(97)00539-5}
}

@article{Lass2023CAMEA,
    author = {Lass, Jakob and Jacobsen, H. and Krighaar, K. M. L. and Graf, D. and Groitl, F. and Herzog, F. and Yamada, M. and K{\"a}gi, C. and M{\"u}ller, R. A. and B{\"u}rge, R. and Schild, M. and Lehmann, M. S. and Bollhalder, A. and Keller, P. and Bartkowiak, M. and Filges, U. and Greuter, U. and Theidel, G. and R{\o}nnow, H. M. and Niedermayer, C. and Mazzone, D. G.},
    title = {Commissioning of the novel {Continuous Angle Multi-energy Analysis} spectrometer at the {Paul Scherrer Institut}},
    journal = {Review of Scientific Instruments},
    year = {2023},
    volume = {94},
    number = {2},
    pages = {023302},
    doi = {10.1063/5.0128226}
}

\end{document}